\documentclass[%
    prd,      
    preprint, 
    showkeys, 
    superscriptaddress, 
    nofootinbib 
]{revtex4}

\usepackage{amsmath,amsfonts,amssymb}
\usepackage{booktabs} 
\usepackage{csquotes} 
\usepackage{enumitem}
\usepackage{graphicx}
\usepackage{tabularx}
\usepackage{multirow}
\graphicspath{{./figures/}}
\usepackage{slashed}
\usepackage{cancel}
\usepackage[normalem]{ulem}

\usepackage{color}
\definecolor{verdes}{cmyk}{0.92,0,0.59,0.4}  
\definecolor{verdec}{cmyk}{0.92,0,0.59,0.15} 

\usepackage{hyperref}
\hypersetup{
    colorlinks=true,
    linkcolor=verdec,
    urlcolor=verdec,
    citecolor=verdec
}

\newcommand{\beq}{\begin{equation}}
\newcommand{\eeq}{\end{equation}}
\newcommand{\bea}{\begin{eqnarray}}
\newcommand{\eea}{\end{eqnarray}}
\newcommand{\barr}{\begin{array}}
\newcommand{\earr}{\end{array}}
\newcommand{\bc}{\begin{center}}
\newcommand{\ec}{\end{center}}
\newcommand{\bit}{\begin{itemize}}
\newcommand{\eit}{\end{itemize}}
\newcommand{\ben}{\begin{enumerate}}
\newcommand{\een}{\end{enumerate}}

\newcommand{\gev}{{\;{\rm GeV}}}
\newcommand{\tev}{{\;{\rm TeV}}}

\begin{document}

\title{\color{verdes} 
Probing Strong First-Order Electroweak Phase Transitions \\ in the Inverted Type-I Two-Higgs-Doublet Model \\ at the HL-LHC and ILC 
}

\author{Kingman Cheung}
\email{cheung@phys.nthu.edu.tw}
\affiliation{Department of Physics, National Tsing Hua University, Hsinchu 300, Taiwan}
\affiliation{Center for Theory and Computation, National Tsing Hua University, Hsinchu 300, Taiwan}

\author{Mohamed Krab}
\email{mkrab@hep1.phys.ntu.edu.tw }
\affiliation{Department of Physics, National Taiwan University, Taipei 106319, Taiwan}

\author{Soojin Lee}
\email{soojin.lee@gapp.nthu.edu.tw}
\affiliation{Department of Physics, National Tsing Hua University, Hsinchu 300, Taiwan}
\affiliation{Center for Theory and Computation, National Tsing Hua University, Hsinchu 300, Taiwan}

\author{Jeonghyeon Song}
\email{jhsong@konkuk.ac.kr}
\affiliation{Department of Physics, Konkuk University, Seoul 05029, Republic of Korea}

\begin{abstract}
We investigate the collider phenomenology of strong first-order electroweak phase transitions (SFOEWPTs) in the inverted Type-I two-Higgs-doublet model, where the heavier CP-even Higgs boson is identified with the observed $125~\mathrm{GeV}$ scalar. For two representative masses of the lighter CP-even Higgs boson, $m_h=70$ and $100~\mathrm{GeV}$, we identify the viable SFOEWPT parameter regions, including both one-step and two-step transitions. At the high-luminosity LHC (HL-LHC), we examine various production mechanisms of the additional Higgs bosons and identify $gg\to A\to Zh$ as the most promising process. For twelve optimistic benchmark points with relatively large signal rates among the SFOEWPT predictions, we perform detector-level analyses using boosted decision trees. At $\sqrt{s}=14~\mathrm{TeV}$ with $3~\mathrm{ab}^{-1}$, the expected significances are $3.36$--$8.49\sigma$ in the $Z(\to\ell^+\ell^-)h(\to b\bar b)$ channel and $3.17$--$19.39\sigma$ in the $Z(\to\ell^+\ell^-)h(\to\gamma\gamma)$ channel. However, most other SFOEWPT parameter points, with larger $\tan\beta$, predict substantially smaller signal rates than these optimistic benchmarks, suggesting that a large portion of the SFOEWPT parameter space will remain beyond the discovery reach of the HL-LHC through these channels. In contrast, at the International Linear Collider (ILC) with $\sqrt{s}=500~\mathrm{GeV}$ and $4~\mathrm{ab}^{-1}$, the $e^+e^-\to Ah$ production cross section is independent of $\tan\beta$, resulting in a much narrower range of signal rates at fixed Higgs masses. Our analysis of $e^+e^-\to Ah\to Zhh\to\ell^+\ell^-b\bar b\,\tau^+\tau^-$ yields significances of $8.2$--$15.4\sigma$ for all twelve benchmark points. These results demonstrate that the ILC offers substantially more uniform sensitivity to the SFOEWPT parameter space than the HL-LHC, with the potential to probe a broad range of viable parameter points within its kinematic reach.
\end{abstract}


\maketitle

\tableofcontents


\section{Introduction}
The discovery of the Higgs boson at the Large Hadron Collider
(LHC) in 2012~\cite{ATLAS:2012yve,CMS:2012qbp} completed the
particle spectrum of the Standard Model (SM).
Despite this success, the SM leaves several fundamental
questions unanswered, indicating that it cannot be a complete
description of nature.
Among them, the origin of the baryon asymmetry of the Universe
(BAU)~\cite{Planck:2018vyg} is one of the most profound, lying
at the interface of particle physics and cosmology.
Generating the BAU dynamically requires the three Sakharov
conditions: baryon-number violation, C and CP violation, and a
departure from thermal equilibrium~\cite{Sakharov:1967dj}.
Electroweak baryogenesis offers a well-motivated framework that
realizes these conditions at the electroweak
scale~\cite{Kuzmin:1985mm,Cohen:1993nk,Rubakov:1996vz,Morrissey:2012db},
with the departure from thermal equilibrium provided by a
first-order electroweak phase transition (EWPT).
The transition must also be strong enough to suppress the
sphaleron-induced washout of the generated baryon asymmetry
in the broken phase~\cite{Kuzmin:1985mm,Shaposhnikov:1987tw};
we refer to such a transition as a strong first-order EWPT
(SFOEWPT).
In the SM, however, electroweak
symmetry breaking proceeds through a smooth
crossover for the observed mass of $125~\mathrm{GeV}$~\cite{Kajantie:1995kf,Kajantie:1996mn,Rummukainen:1998as,Csikor:1998eu,DOnofrio:2015gop}.
Since the EWPT is governed by the Higgs potential, realizing
an SFOEWPT requires beyond-the-SM (BSM)  physics that modifies it.
The most natural possibility is an extended Higgs sector with
additional scalar states near the electroweak scale that couple
sizably to the Higgs field.
In addition, such BSM states are well-motivated targets for collider
searches~\cite{Morrissey:2012db,Ramsey-Musolf:2019lsf}.

The two-Higgs-doublet model (2HDM)~\cite{Branco:2011iw}
is one of the simplest extensions of the SM scalar sector
that can accommodate an
SFOEWPT~\cite{Fromme:2006cm,Cline:2011mm,Dorsch:2013wja,Basler:2016obg,Dorsch:2016nrg,Andersen:2017ika,Su:2020pjw,Goncalves:2021egx,Cho:2026pfw}.
Its physical spectrum consists of two CP-even Higgs bosons
($h$ and $H$), one CP-odd Higgs boson ($A$), and a pair of
charged Higgs bosons ($H^\pm$).
An SFOEWPT is favored when the additional Higgs bosons are not decoupled,
i.e., when their masses arise mainly from the quartic couplings rather than
from $M^2 \equiv m_{12}^2/(\sin\beta \cos\beta)$~\cite{Kanemura:2004ch,Dorsch:2013wja,Dorsch:2014qja,Dorsch:2017nza,Bernon:2017jgv},
where $m_{12}^2$ is the soft $Z_2$-breaking parameter; such non-decoupling
configurations enhance the potential barrier between competing phases.
In addition, the extended scalar sector allows multistep
phase transitions, in which the Universe passes through one
or more intermediate vacua before settling into the present
electroweak
vacuum~\cite{Land:1992sm,Patel:2012pi,Inoue:2015pza,Blinov:2015sna,Lee:2025hgb,Cho:2026uoc}.
These features closely tie the thermal history of electroweak
symmetry breaking to the Higgs spectrum and interactions that
can be probed at colliders.

Most studies of the SFOEWPT in the 2HDM have focused on the
normal scenario (NS), in which the lighter CP-even Higgs boson $h$
is identified with the observed $125~\mathrm{GeV}$ scalar.
In this work, we consider the inverted scenario
(IS)~\cite{Bernon:2014nxa,Bernon:2015wef}, in which the
heavier CP-even Higgs boson $H$ is the observed scalar and
$m_h<125~\mathrm{GeV}$.
The IS is cosmologically interesting: multistep SFOEWPTs
are more common in the IS~\cite{Lee:2025hgb} than in the
normal scenario~\cite{Cho:2026pfw}.
Beyond this cosmological appeal, the IS is particularly
attractive for collider studies of the SFOEWPT for three reasons.
First, the IS does not admit the conventional decoupling limit:
perturbativity, perturbative
unitarity~\cite{Kanemura:1993hm,Akeroyd:2000wc,Ginzburg:2005dt},
and electroweak precision data~\cite{Peskin:1990zt,Peskin:1991sw}
impose relatively low upper bounds on $m_A$ and
$m_{H^\pm}$~\cite{Bernon:2015wef}, keeping the additional
Higgs bosons within the reach of high-energy colliders.
For the same reason, the IS is a natural setting for the
non-decoupling scalar interactions that favor an SFOEWPT.
Second, a light $h$ with $m_h<125~\mathrm{GeV}$ remains viable
despite extensive direct searches.
Its couplings to weak gauge-boson pairs ($hVV$, $V=W,Z$) are
proportional to $\sin(\beta-\alpha)$ and are therefore suppressed
near the IS alignment limit,
$|\cos(\beta-\alpha)|\simeq1$~\cite{Gunion:2002zf,Carena:2013ooa,Bernon:2015wef},
which relaxes the constraints from light-scalar searches at
LEP~\cite{LEPWorkingGroupforHiggsbosonsearches:2003ing,OPAL:2002ifx}
and the LHC~\cite{CMS:2018cyk,CMS:2024yhz,ATLAS:2024bjr}.
Third, the IS provides efficient search channels for $A$ and $h$
that proceed through gauge interactions.
The Higgs alignment limit maximizes the $ZAh$ coupling, which is
proportional to $\cos(\beta-\alpha)$, so both the decay $A\to Zh$ and the associated production of $A$ and $h$ proceed with unsuppressed gauge strength.
The decay $A\to Zh$ is the IS counterpart of $A\to ZH$, which has
been proposed as a smoking-gun signature of an SFOEWPT in the
normal scenario~\cite{Dorsch:2014qja,Biekotter:2023eil}.\footnote{ATLAS
and CMS have searched for a heavy neutral Higgs boson decaying
into a $Z$ boson and a lighter neutral Higgs boson~\cite{ATLAS:2018oht,CMS:2019ogx,ATLAS:2020gxx,ATLAS:2023zkt}.}

Among the four Yukawa types~\cite{Aoki:2009ha}, we focus on
Type-I.
In Type-II and Type-Y, the measured rate of $b\to s\gamma$
requires a heavy charged Higgs
boson~\cite{Misiak:2017bgg,Misiak:2020vlo}, which is difficult
to reconcile with the upper bound on $m_{H^\pm}$ in the IS.
Type-I, in contrast, permits a relatively light
$H^\pm$~\cite{Cheung:2022ndq}.\footnote{Type-X shares the quark Yukawa couplings of Type-I and
thus also evades the $b\to s\gamma$ bound, making it another
interesting possibility for the IS.
However, its lepton Yukawa couplings grow with $\tan\beta$, making
$A\to\tau^+\tau^-$ and $h\to\tau^+\tau^-$ important decay modes,
so its collider phenomenology differs from that of Type-I.
We do not consider Type-X in this work.}

In the inverted Type-I, a central question for collider phenomenology
is whether the entire SFOEWPT parameter space can be probed
experimentally.
Collider sensitivities, however, are often evaluated for a small
number of benchmark points, which may not adequately represent
the full parameter space.
It is therefore essential to identify the full parameter space
that supports an SFOEWPT and satisfies the theoretical and
experimental constraints.
We will show that the SFOEWPT requirement tightly constrains the
scalar mass spectrum, yielding robust predictions for processes
governed by gauge interactions.
However, it still allows a wide range of other parameters, most
notably $\tan\beta$.
Consequently, production cross sections driven by Yukawa
interactions, such as gluon fusion with its $1/\tan^2\beta$ scaling
in Type-I, remain highly uncertain.

This $\tan\beta$ dependence is particularly pronounced at hadron
colliders.
At the LHC, the dominant production mechanism of the
pseudoscalar $A$ in the parameter region of interest is gluon
fusion via a top-quark loop~\cite{Spira:1995rr}.
Since the Yukawa couplings of $A$ in Type-I scale as
$\cot\beta$, the production cross section is proportional to
$1/\tan^2\beta$.
Consequently, the signal rates can vary considerably among
SFOEWPT parameter points with the same scalar masses.
At an $e^+e^-$ collider, by contrast, the associated
production $e^+e^-\to Z^*\to Ah$ is governed by the $ZAh$
gauge coupling, which is nearly maximal in the IS alignment
limit and independent of $\tan\beta$.
The resulting signal rates are therefore determined largely
by $m_A$ and $m_h$, except where the decay branching ratios
are strongly modified, such as near the fermiophobic limit
of $h$~\cite{Kim:2022nmm,Kim:2023lxc,Wang:2023pqx}.
This contrasting $\tan\beta$ dependence motivates a direct
comparison of the discovery potential at the high-luminosity LHC
(HL-LHC)~\cite{ZurbanoFernandez:2020cco,Cepeda:2019klc}
and a lepton collider.
For the latter, we consider the International Linear Collider
(ILC) at
$\sqrt{s}=500~\mathrm{GeV}$~\cite{Behnke:2013xla,Bambade:2019fyw,ILCInternationalDevelopmentTeam:2022izu},
because for most of the SFOEWPT parameter space the production
threshold $m_A+m_h$ exceeds the $240$--$250~\mathrm{GeV}$
center-of-mass energies of Higgs
factories~\cite{Fujii:2017vwa,CEPCStudyGroup:2018ghi,FCC:2018evy}.

In this work, we perform such a comparison in the inverted
Type-I 2HDM.
For two representative masses of the lighter CP-even Higgs
boson, $m_h=70$ and $100~\mathrm{GeV}$, we identify the SFOEWPT
parameter regions using the one-loop thermally resummed
effective potential~\cite{Parwani:1991gq,Arnold:1992rz},
subject to theoretical and experimental constraints.
We characterize one-step and two-step transitions separately
and examine the production cross sections and decay branching
ratios of the additional Higgs bosons over the resulting
parameter space.
For the HL-LHC, we survey the production mechanisms of the
additional Higgs bosons and identify $gg\to A\to Zh$, followed
by $Z\to\ell^+\ell^-$ and $h\to b\bar b$ or $h\to\gamma\gamma$,
as promising discovery channels.
For the detector-level signal-to-background analyses, we
select twelve benchmark points whose signal rates lie near the
upper envelope of the predictions for the SFOEWPT parameter
points.
Using cut-based selections and boosted decision trees (BDTs),
we assess the discovery prospects at the HL-LHC.
Although these benchmark points are deliberately optimistic,
not all of them reach discovery-level significance at the
HL-LHC, suggesting that generic SFOEWPT parameter points with
larger $\tan\beta$ will be even harder to probe.
We then investigate
$e^+e^-\to Ah\to Zhh\to\ell^+\ell^-b\bar b\tau^+\tau^-$
at the ILC with $\sqrt{s}=500~\mathrm{GeV}$ and an integrated
luminosity of $4~\mathrm{ab}^{-1}$~\cite{Barklow:2015tja}.
Since the signal rate at the ILC is nearly independent of
$\tan\beta$, high significances are obtained across the
SFOEWPT parameter points.
By comparing the signal-rate distributions and the
detector-level sensitivities, we show that the ILC can probe
the SFOEWPT parameter space that remains challenging at the
HL-LHC.

The remainder of this paper is organized as follows.
In Sec.~\ref{sec-review}, we review the Type-I 2HDM and the theoretical
framework for the EWPT.
Section~\ref{sec-characteristics-SFOEWPT} presents the parameter scan and the
characteristics of the SFOEWPT parameter points in the IS.
In Sec.~\ref{sec-cross-sections-LHC}, we examine the production mechanisms of the
additional Higgs bosons at the HL-LHC and identify the
promising channels.
Section~\ref{sec-analysis-LHC} presents the detector-level analyses of the
$pp\to Zb\bar b$ and $pp\to Z\gamma\gamma$ channels at the
HL-LHC, and Sec.~\ref{sec-analysis-ILC} presents the corresponding analysis at
the ILC.
Finally, Sec.~\ref{sec-conclusions} summarizes our conclusions.


\section{Review of the SFOEWPT in the Type-I 2HDM}
\label{sec-review}

\subsection{The Type-I two-Higgs-doublet model}
\label{subsec-model}

The 2HDM contains two complex $SU(2)_L$ doublet scalar fields,
$\Phi_1$ and $\Phi_2$, both with hypercharge $Y=1/2$ in the
convention $Q=T_3+Y$~\cite{Branco:2011iw}:
\begin{equation}
\label{eq:phi:fields}
\Phi_i =
\begin{pmatrix}
w_i^+ \\
\dfrac{v_i+\rho_i+i\eta_i}{\sqrt{2}}
\end{pmatrix},
\qquad (i=1,2),
\end{equation}
where $v_1$ and $v_2$ are the vacuum expectation values (VEVs)
of the two doublets.
Their quadrature sum,
$v=\sqrt{v_1^2+v_2^2}\simeq246~\mathrm{GeV}$, sets the
electroweak scale, and their ratio defines
$\tan\beta=v_2/v_1$.

To avoid tree-level flavor-changing neutral currents, we impose
a discrete $Z_2$ symmetry under which $\Phi_1\to\Phi_1$ and
$\Phi_2\to-\Phi_2$~\cite{Glashow:1976nt,Paschos:1976ay}.
The most general CP-conserving scalar potential with a softly
broken $Z_2$ symmetry is
\begin{equation}
\label{eq:VPhi}
\begin{split}
V_\Phi(\Phi_1,\Phi_2)
&=m^2_{11}\Phi^\dagger_1\Phi_1
 +m^2_{22}\Phi^\dagger_2\Phi_2
 -m^2_{12}(\Phi^\dagger_1\Phi_2+\mathrm{h.c.})\\
&\quad
 +\frac{\lambda_1}{2}(\Phi^\dagger_1\Phi_1)^2
 +\frac{\lambda_2}{2}(\Phi^\dagger_2\Phi_2)^2\\
&\quad
 +\lambda_3(\Phi^\dagger_1\Phi_1)
            (\Phi^\dagger_2\Phi_2)
 +\lambda_4(\Phi^\dagger_1\Phi_2)
            (\Phi^\dagger_2\Phi_1)\\
&\quad
 +\frac{\lambda_5}{2}
 \left[(\Phi^\dagger_1\Phi_2)^2+\mathrm{h.c.}\right],
\end{split}
\end{equation}
where all parameters are real and the $m_{12}^2$ term softly
breaks the $Z_2$ symmetry.
After electroweak symmetry breaking, the physical scalar spectrum
consists of two CP-even Higgs bosons, $h$ and $H$ with
$m_h<m_H$, one CP-odd Higgs boson $A$, and a pair of charged
Higgs bosons $H^\pm$.
The CP-even mass eigenstates are obtained by rotating
$(\rho_1,\rho_2)$ through the mixing angle $\alpha$, while the
CP-odd and charged states are obtained by rotating
$(\eta_1,\eta_2)$ and $(w_1^\pm,w_2^\pm)$ through $\beta$.

With $v$ fixed, we take the physical input parameters to be
\begin{equation}
\label{eq-model-parameters}
\left\{
m_h,\;m_H,\;m_A,\;m_{H^\pm},\;
\tan\beta,\;\cos(\beta-\alpha),\;m_{12}^2
\right\}.
\end{equation}
The quartic couplings $\lambda_{1,\ldots,5}$ are expressed in
terms of these parameters, and $m_{11}^2$ and $m_{22}^2$ are
fixed by the minimization conditions of the potential.

The SM-like Higgs direction is
\begin{equation}
h_{\rm SM}
=\sin(\beta-\alpha)h+\cos(\beta-\alpha)H.
\end{equation}
The observed $125~\mathrm{GeV}$ Higgs
boson~\cite{ATLAS:2012yve,CMS:2012qbp} can therefore be
identified either with the lighter state $h$, as in the NS, or
with the heavier state $H$, as in the IS.
The corresponding alignment limits are
$|\sin(\beta-\alpha)|\simeq1$ and $|\cos(\beta-\alpha)|\simeq1$,
respectively.
In this work, we focus on the IS, where $m_H=125~\mathrm{GeV}$
and $m_h<125~\mathrm{GeV}$.
Unlike the NS, the IS does not admit the conventional decoupling
limit, because perturbativity and perturbative unitarity, together
with the electroweak precision constraints from the oblique
parameters $S$, $T$, and $U$, impose upper bounds on $m_A$ and
$m_{H^\pm}$~\cite{Cheung:2022ndq,Lee:2022gyf}.

This restricted mass spectrum also constrains the choice of
Yukawa type.
Depending on the $Z_2$ charges of the right-handed fermions, the
2HDM admits four Yukawa types: I, II, X, and
Y~\cite{Aoki:2009ha}.
In Type-II and Type-Y, the $b\to s\gamma$ constraint requires
$m_{H^\pm}\gtrsim 580~\mathrm{GeV}$~\cite{Biekotter:2024ykp,Biekotter:2025fjx},
based on the NNLO SM prediction~\cite{Misiak:2020vlo},
which is difficult to reconcile with the theoretical and
electroweak precision constraints in the IS.
In Type-I, by contrast, the $b\to s\gamma$ constraint is much
weaker and allows a relatively light charged Higgs boson.
This makes the Type-I 2HDM in the IS particularly attractive for
collider searches.

We therefore study the collider phenomenology of the SFOEWPT
parameter regions in the inverted Type-I 2HDM, defined by
\begin{equation}
\label{eq-model-scenario}
\text{Inverted Type-I 2HDM:}\qquad
m_H=125~\mathrm{GeV}.
\end{equation}
In Type-I, all quarks and charged leptons couple only to
$\Phi_2$, so the Yukawa coupling modifiers of the CP-even Higgs
bosons, normalized to their SM values, are universal for
$f=u,d,\ell$:
\begin{equation}
\label{eq-Yukawa}
\begin{split}
\xi_f^h
&=\frac{\cos\alpha}{\sin\beta}
=\sin(\beta-\alpha)
 +\frac{\cos(\beta-\alpha)}{\tan\beta},\\
\xi_f^H
&=\frac{\sin\alpha}{\sin\beta}
=\cos(\beta-\alpha)
 -\frac{\sin(\beta-\alpha)}{\tan\beta}.
\end{split}
\end{equation}
For the CP-odd Higgs boson, the Yukawa coupling modifiers
satisfy $|\xi_f^A|=\cot\beta$.

The couplings of the CP-even Higgs bosons to weak gauge-boson
pairs ($V=W,Z$), normalized to their SM values, are
\begin{equation}
\label{eq-gauge-couplings}
\kappa_V^h=\sin(\beta-\alpha),
\qquad
\kappa_V^H=\cos(\beta-\alpha).
\end{equation}
In addition, the $ZAh$ and $ZAH$ couplings are proportional to
$\cos(\beta-\alpha)$ and $\sin(\beta-\alpha)$, respectively, and
the $H^\pm W^\mp h$ and $H^\pm W^\mp H$ couplings follow the
same pattern.
These gauge interactions, together with the scalar mass spectrum
and the scalar self-couplings, govern the production and decay
of the additional Higgs bosons.

\subsection{Electroweak phase transitions}
\label{subsec-EWPT}

The thermal history of electroweak symmetry breaking is governed
by the finite-temperature effective
potential~\cite{Espinosa:1992kf,Herring:2024pqa,Chakrabortty:2024wto,Masina:2025pnp}.
We consider spatially homogeneous classical background fields
\begin{equation}
\label{eq-classical-field}
\Phi_1^c=\frac{1}{\sqrt{2}}
\begin{pmatrix}0\\w_1\end{pmatrix},
\qquad
\Phi_2^c=\frac{1}{\sqrt{2}}
\begin{pmatrix}0\\w_2+iw_3\end{pmatrix},
\end{equation}
where the CP-odd background $w_3$ allows for CP-violating field
configurations in intermediate phases, even though the scalar
potential and the zero-temperature vacuum conserve CP.

We compute the one-loop finite-temperature effective potential
in the Landau gauge,
\begin{equation}
\label{eq-Veff}
V_{\rm eff}(\vec w,T)
=V_{\rm tree}(\vec w)
+V_{\rm CW}(\vec w)
+V_{\rm CT}(\vec w)
+V_T(\vec w,T),
\end{equation}
where $\vec w=(w_1,w_2,w_3)$, $V_{\rm tree}$ is the tree-level
potential, $V_{\rm CW}$ is the Coleman--Weinberg correction,
$V_{\rm CT}$ contains the counterterms, and $V_T$ is the thermal
contribution.
The explicit expressions and the renormalization prescription
are given in our previous work~\cite{Lee:2025hgb}.

An essential ingredient of the finite-temperature calculation is
the resummation of daisy diagrams.
Bosonic Matsubara zero modes induce infrared enhancements that
invalidate the naive perturbative expansion near the phase
transition~\cite{Dolan:1973qd,Linde:1980ts,Parwani:1991gq,Arnold:1992rz}.
Two widely used resummation prescriptions are the
Parwani~\cite{Parwani:1991gq} and
Arnold--Espinosa~\cite{Arnold:1992rz} schemes.
We adopt the Parwani scheme, since recent studies indicate that
its predictions are closer to those of the self-consistent
partial-dressing approach, particularly in the
2HDM~\cite{Bahl:2024ykv,Bittar:2025lcr,Cho:2026pfw,Qiu:2026bje}.
In this scheme, the field-dependent bosonic squared masses in
the one-loop contributions are replaced by their thermally
corrected counterparts,
\begin{equation}
\label{eq-thermal-mass}
M_i^2(\vec w,T)=m_i^2(\vec w)+\Pi_i(T),
\end{equation}
where $\Pi_i(T)$ is the leading-order thermal self-energy of the
corresponding bosonic mode.

Using the resummed effective potential in \autoref{eq-Veff}, we
trace the evolution of the vacuum structure as the Universe
cools.
At sufficiently high temperatures, the electroweak-symmetric
phase is energetically favored.
As the temperature decreases, additional local minima may
appear, giving rise to competing phases.
If two such minima are separated by a potential barrier, the
transition between them can be first order.
The critical temperature $T_c$ is the temperature at which the
two minima are degenerate in free energy.
Below $T_c$, the transition proceeds through thermal tunneling:
bubbles of the new phase nucleate at the nucleation temperature
$T_n$~\cite{Coleman:1977py,Callan:1977pt,Linde:1981zj,Bardsley:2021lmq,Lofgren:2021ogg,Athron:2022mmm}.
As the bubbles expand and coalesce, the transition reaches the
percolation temperature $T_p$, at which about 29\% of the volume
of the Universe has been converted to the new phase.

An intriguing feature of the EWPT in extended scalar sectors is
the possibility of multistep phase
transitions~\cite{Land:1992sm,Patel:2012pi,Inoue:2015pza,Blinov:2015sna,Ramsey-Musolf:2017tgh,Chala:2018opy,Morais:2019fnm,Fabian:2020hny}.
In evolving from the electroweak-symmetric phase
$\mathcal{P}_{\rm sym}$ to the present electroweak vacuum
$\mathcal{P}_{\rm vac}$, the Universe may pass through one or
more intermediate phases.
In a one-step transition, the Universe proceeds directly to
$\mathcal{P}_{\rm vac}$,
\begin{equation}
\label{eq-one-step}
\text{One-step:}\qquad
\mathcal{P}_{\rm sym}\longrightarrow
\mathcal{P}_{\rm vac},
\end{equation}
whereas a two-step transition passes through an intermediate
phase $\mathcal{P}_{\rm int}$,
\begin{equation}
\label{eq-two-step}
\text{Two-step:}\qquad
\mathcal{P}_{\rm sym}\longrightarrow
\mathcal{P}_{\rm int}\longrightarrow
\mathcal{P}_{\rm vac}.
\end{equation}

We quantify the strength of the EWPT by the order parameter
$\xi_p$ evaluated at the percolation temperature.
For the $i$-th stage of a multistep EWPT,
$\mathcal{P}_i\to\mathcal{P}_{i+1}$ with
$\mathcal{P}_1\equiv\mathcal{P}_{\rm sym}$, it is defined as
\begin{equation}
\label{eq-xip}
\xi_p^{(i)}\equiv
\frac{\Delta v_i(T_p^{(i)})}{T_p^{(i)}},
\end{equation}
where $T_p^{(i)}$ is the percolation temperature of that stage
and
\begin{equation}
\Delta v_i(T)=
\left|
\vec{w}^{(i+1)}(T)-\vec{w}^{(i)}(T)
\right|
\end{equation}
is the field-space distance between the minima
$\vec w^{(i)}(T)$ and $\vec w^{(i+1)}(T)$ of the successive
phases.
For a one-step transition, $\Delta v_1(T)$ reduces to the
magnitude of the broken-phase VEV.

An SFOEWPT is needed to suppress the washout of baryon number by
sphaleron processes in the broken phase.
The sphaleron rate in the broken phase is suppressed by
$\exp[-E_{\rm sph}(T)/T]$, and since $E_{\rm sph}(T)$ is
approximately proportional to $v(T)$, a sufficiently large
$v(T)/T$ is required.
We therefore adopt the criterion
\begin{equation}
\label{eq-SFOEWPT-condition}
\text{SFOEWPT:}\qquad \xi_p>1.
\end{equation}
For multistep transitions, we apply this criterion to each stage
and classify the transition as an SFOEWPT if at least one stage
satisfies it.

\section{Characteristics of the SFOEWPT Parameter Points in the Inverted Scenario}
\label{sec-characteristics-SFOEWPT}

In the IS, we fix the mass of the heavier CP-even Higgs boson at
$m_H=125\gev$ and consider two representative masses for the
lighter one, $m_h=70\gev$ and $100\gev$.
For each $m_h$, we perform a random scan over
\begin{equation}
\label{eq-scan-range}
\begin{alignedat}{3}
m_A &\in [30, 700]\gev, &\quad
m_{H^\pm} &\in [80, 700]\gev, &\quad
\sin(\beta-\alpha) &\in [-0.5, 0.5], \\
\tan\beta &\in [1, 40], &\quad
m_{12}^2 &\in [0, 2\times 10^4]\gev^2 ,
\end{alignedat}
\end{equation}
and retain the parameter points that satisfy the following
theoretical and experimental constraints:
\begin{enumerate}[label=(\roman*)]
\item The scalar potential is bounded from
below~\cite{Ivanov:2006yq}, the electroweak vacuum is the global
minimum~\cite{Barroso:2013awa}, the scalar scattering amplitudes
satisfy tree-level perturbative
unitarity~\cite{Akeroyd:2000wc, Ginzburg:2005dt}, and the quartic
couplings among the physical Higgs bosons are below $4\pi$ in
magnitude at the electroweak scale.

These conditions are checked with \texttt{2HDMC} version
1.8.0~\cite{Eriksson:2009ws}.
\item The oblique parameters $S$, $T$, and
$U$~\cite{Grimus:2008nb} agree at the 95\% confidence level with
the global fit $S=0.021\pm0.096$, $T=0.040\pm0.12$, and
$U=0.008\pm0.092$, with correlation coefficients
$\rho_{ST}=0.91$, $\rho_{SU}=-0.62$, and
$\rho_{TU}=-0.83$~\cite{ParticleDataGroup:2024cfk}.
\item The constraints from flavor-changing neutral current
processes in $B$ physics on the $(m_{H^\pm},\tan\beta)$
plane~\cite{Haller:2018nnx} are satisfied.
\item The 95\% confidence level exclusion limits from direct
searches for additional Higgs bosons at LEP and
the LHC are satisfied, and the signal strengths of the observed
Higgs boson are consistent with the measurements, with a
$\chi^2$ within $2\sigma$ of the SM value.
Both are evaluated with \texttt{HiggsTools} version
1.2~\cite{Bahl:2022igd}.
\end{enumerate}
The last three sets of constraints are evaluated with
\texttt{ScannerS} version 2.0.1~\cite{Muhlleitner:2020wwk},
which calls \texttt{HiggsTools} for the last set.
We refer to the parameter points that pass all the constraints
as physical parameter points.

For each $m_h$, we collect $10^5$ physical parameter points and
pass all of them to \texttt{BSMPT} version
3.1.14~\cite{Basler:2018cwe,Basler:2020nrq,Basler:2024aaf},
which traces the thermal history of the scalar potential and
computes the order parameter $\xi_p$ for every transition step.
We use the Parwani resummation scheme (Sec.~\ref{subsec-EWPT})
and a bubble wall velocity of
$v_{\rm w}=0.6$~\cite{Megevand:2009gh,Lee:2025hgb,Cho:2026pfw}.
A point is retained as an SFOEWPT parameter point if it
satisfies the cosmological viability criteria of Appendix~A in
Ref.~\cite{Cho:2026pfw} and the SFOEWPT criterion of
\autoref{eq-SFOEWPT-condition} in at least one transition step.
We denote the $i$-th step of an $n$-step transition by
$\text{PT}_{i}^{(n\text{-step})}$.
We find 2,471 (3,061) SFOEWPT parameter points for
$m_h=70\gev$ ($100\gev$).
For $m_h=100\gev$, all of them proceed through a one-step
transition, $\text{PT}_{1}^{(1\text{-step})}$.
For $m_h=70\gev$, 2,283 points proceed through a one-step
transition and 188 through a two-step transition, in which
either the first step, $\text{PT}_{1}^{(2\text{-step})}$, or the
second step, $\text{PT}_{2}^{(2\text{-step})}$, is strong.
No transitions with three or more steps are found.

\begin{figure}[t]
\centering
\includegraphics[width=\textwidth]{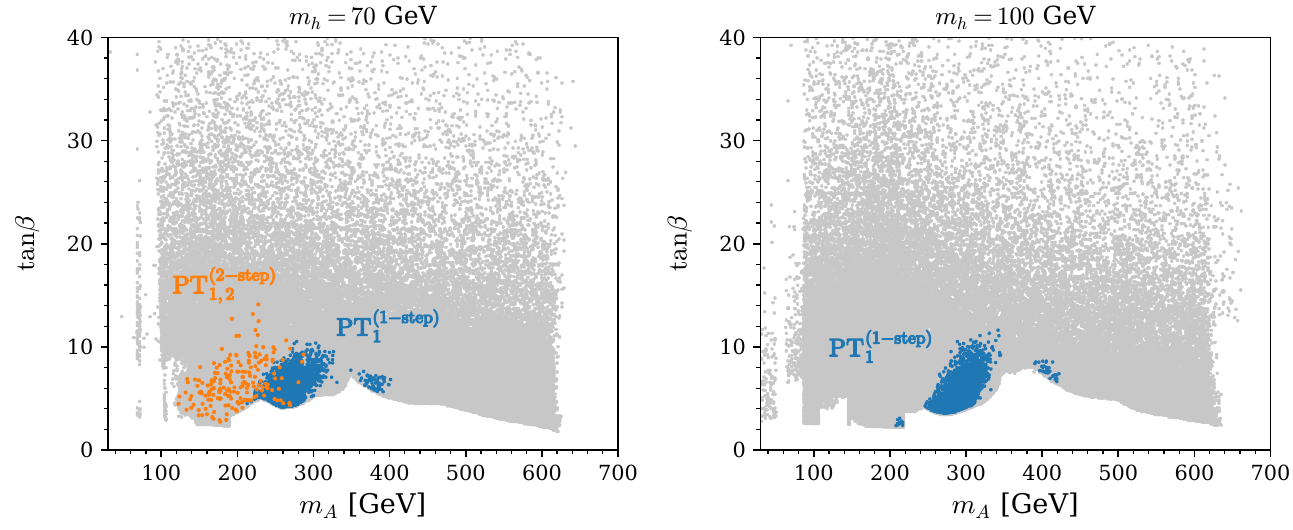}
\caption{
The SFOEWPT parameter points in the $(m_A,\tan\beta)$ plane for
$m_h=70\gev$ (left) and $100\gev$ (right).
Blue points realize the SFOEWPT through a one-step transition,
$\text{PT}_{1}^{(1\text{-step})}$, and orange points through a
two-step transition, $\text{PT}_{1,2}^{(2\text{-step})}$.
Gray points show all $10^5$ physical parameter points, i.e.,
those that satisfy the theoretical and experimental constraints.
}
\label{fig-mA-tb}
\end{figure}

\autoref{fig-mA-tb} shows the SFOEWPT parameter points in the
$(m_A,\tan\beta)$ plane.
While the physical parameter points (gray) cover almost the
entire scanned range of $\tan\beta$ for $m_A\lesssim 660\gev$,
the SFOEWPT condition confines the viable points to a much
smaller region.
For one-step transitions, the SFOEWPT parameter points lie in
$m_A\in[213,401]\gev$ and $\tan\beta\in[4.1, 10.5]$ for
$m_h=70\gev$, and in $m_A\in[208,422]\gev$ and
$\tan\beta\in[2.4, 11.6]$ for $m_h=100\gev$.
For these points, the charged Higgs boson is nearly degenerate
with the pseudoscalar, $|m_{H^\pm}-m_A|\lesssim 35\gev$, as
required by the oblique parameters.
The two-step transitions at $m_h=70\gev$ extend the SFOEWPT
region toward lighter pseudoscalars, $m_A\in[123,287]\gev$, over
a somewhat wider range, $\tan\beta\in[2.7, 14.1]$, and overlap
with the one-step region for $m_A\gtrsim 213\gev$.

For both values of $m_h$, the SFOEWPT parameter points satisfy
$|\sin(\beta-\alpha)|\lesssim 0.26$ and
$m_{12}^2\lesssim 2.7\times10^3\gev^2$.
The corresponding mass scale
$M\equiv\sqrt{m_{12}^2/(\sin\beta\cos\beta)}\lesssim 104\gev$ is
well below $m_A$, so the masses of $A$ and $H^\pm$ arise mainly
from the quartic couplings, the non-decoupling configuration
that favors an SFOEWPT.

\begin{figure}[t]
\centering
\includegraphics[width=\textwidth]{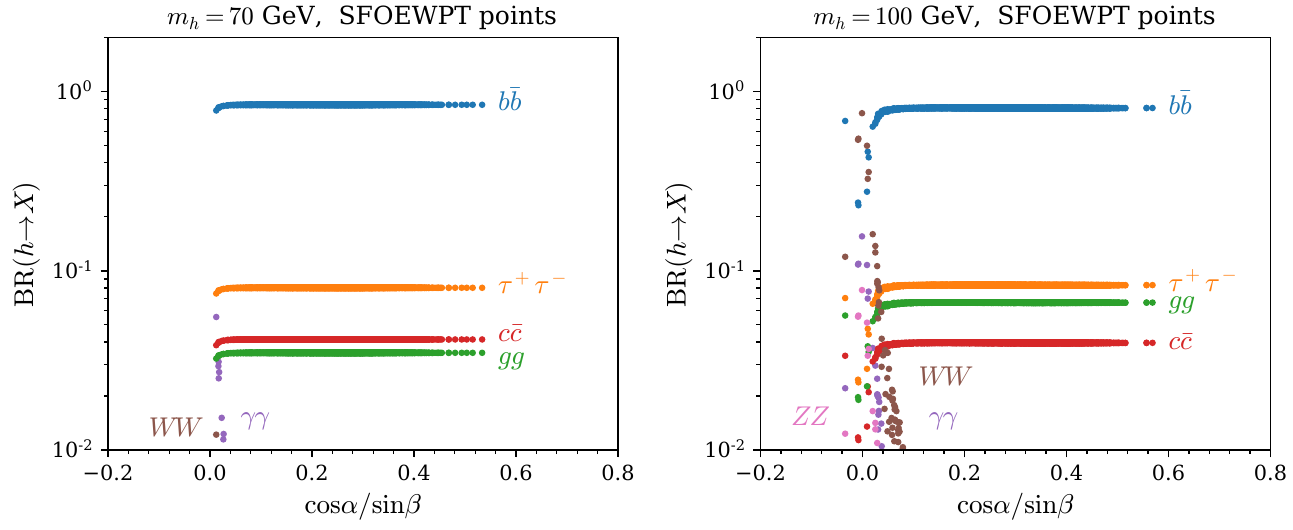}
\caption{
Branching ratios of the lighter CP-even Higgs boson,
$\mathrm{BR}(h\to X)$, as functions of the Yukawa coupling
modifier $\xi^h_f=\cos\alpha/\sin\beta$ for the SFOEWPT
parameter points with $m_h=70\gev$ (left) and $100\gev$ (right).
Only branching ratios above $10^{-2}$ are shown.
Each mode is plotted in the color of its label; the $WW$
(brown), $ZZ$ (pink), and $\gamma\gamma$ (purple) modes appear
only near the fermiophobic limit, $\xi^h_f\simeq 0$.
}
\label{fig-br-h}
\end{figure}

We now turn to the decays of the light Higgs boson $h$, whose
branching ratios are computed with \texttt{HDECAY} version
6.60~\cite{Djouadi:1997yw,Djouadi:2018xqq} through
\texttt{ScannerS}.
In Type-I, all Yukawa couplings of $h$ are rescaled by the
common factor $\xi^h_f$ in \autoref{eq-Yukawa}, so the ratios
among the fermionic partial widths are the same as for an SM
Higgs boson of the same mass.
\autoref{fig-br-h} shows the branching ratios of the main decay
modes of $h$ as functions of $\xi^h_f$ for the SFOEWPT parameter
points.
Away from the fermiophobic limit, defined by $\xi^h_f=0$,
$h\to b\bar b$ dominates with $\mathrm{BR}(h\to b\bar b)\simeq 0.84$ ($0.81$)
for $m_h=70\gev$ ($100\gev$), followed by $h\to\tau^+\tau^-$
with $\mathrm{BR}\simeq 0.08$.
Next come $h\to c\bar c$ and $h\to gg$, whose order depends on
$m_h$.
Since the top-quark loop in $h\to gg$ carries the same factor
$\xi^h_f$ as the fermionic decays, this factor cancels in the
ratio $\Gamma(h\to gg)/\Gamma(h\to c\bar c)$, which therefore
follows its SM value and scales approximately as $m_h^2/m_c^2$.
The ratio grows from about 0.8 at $m_h=70\gev$ to about 1.7 at
$m_h=100\gev$, crossing unity around $m_h\approx 80\gev$.
Hence $h\to c\bar c$ exceeds $h\to gg$ for $m_h=70\gev$, whereas
$h\to gg$ exceeds $h\to c\bar c$ for $m_h=100\gev$.

Unlike $h\to gg$ and the fermionic decays, which all scale with
$\xi^h_f$, the loop-induced decay $h\to\gamma\gamma$ proceeds
through $W$-boson and charged-Higgs loops in addition to fermion
loops, so its branching ratio is not fixed by $\xi^h_f$ alone.
Its branching ratio becomes sizable only near the fermiophobic
limit.
Away from this limit, the $W$-boson loop, suppressed by
$\sin(\beta-\alpha)$, and the top-quark loop, suppressed by
$\xi^h_f$, are comparable in size, so that
$\mathrm{BR}(h\to\gamma\gamma)$ stays below $10^{-3}$.

Near the fermiophobic limit, where a negative
$\sin(\beta-\alpha)$ cancels the $\cos(\beta-\alpha)/\tan\beta$
term in \autoref{eq-Yukawa}, all fermionic decays are
suppressed, while the $W$-boson and charged-Higgs loops in
$h\to\gamma\gamma$ survive.
As a result, $\mathrm{BR}(h\to\gamma\gamma)$ rises steeply,
reaching $5.5\%$ ($16\%$) for $m_h=70\gev$ ($100\gev$).
Decays into weak-boson pairs also become visible near this
limit.
For $m_h=70\gev$, below the $W$-boson mass, both $W$ bosons in
$h\to WW$ are off shell, and $\mathrm{BR}(h\to WW)$ reaches only
about $1\%$.
For $m_h=100\gev$, only one of the two weak bosons in $h\to WW$
and $h\to ZZ$ is off shell, and $\mathrm{BR}(h\to WW)$ and
$\mathrm{BR}(h\to ZZ)$ reach $76\%$ and $7.8\%$, respectively.

\section{Promising Channels to Probe the SFOEWPT Parameter Points at the HL-LHC}
\label{sec-cross-sections-LHC}

Having identified the SFOEWPT parameter points, we now turn to the
production of the BSM Higgs bosons at the HL-LHC with
$\sqrt{s}=14~\mathrm{TeV}$.
We begin with the production of $A$ via gluon fusion, followed by
the decay $A\to Zh$~\cite{Bhattacharya:2021hae,Goncalves:2022wbp}.
For gluon fusion, we present the signal rate
$\sigma(gg\to A)\times\mathrm{BR}(A\to Zh)$, where
$\sigma(gg\to A)$ is computed at NNLO with \texttt{SusHi}
version 1.7.0~\cite{Harlander:2012pb,Harlander:2016hcx} and
$\mathrm{BR}(A\to Zh)$ with \texttt{HDECAY} as in
Sec.~\ref{sec-characteristics-SFOEWPT}.
For the other processes, we present the production cross
sections without branching ratios, computed at leading order
with \texttt{MadGraph5\_aMC@NLO} version
3.5.12~\cite{Alwall:2014hca}.
We first discuss the processes driven by Yukawa interactions,
whose rates depend on $\tan\beta$, and then the electroweak
pair-production processes, whose rates are essentially fixed by
the scalar masses.
Based on this survey, we identify the most promising channel and
select the benchmark points for the detector-level analyses.

\begin{figure}[t]
    \centering
    \includegraphics[width=\textwidth]{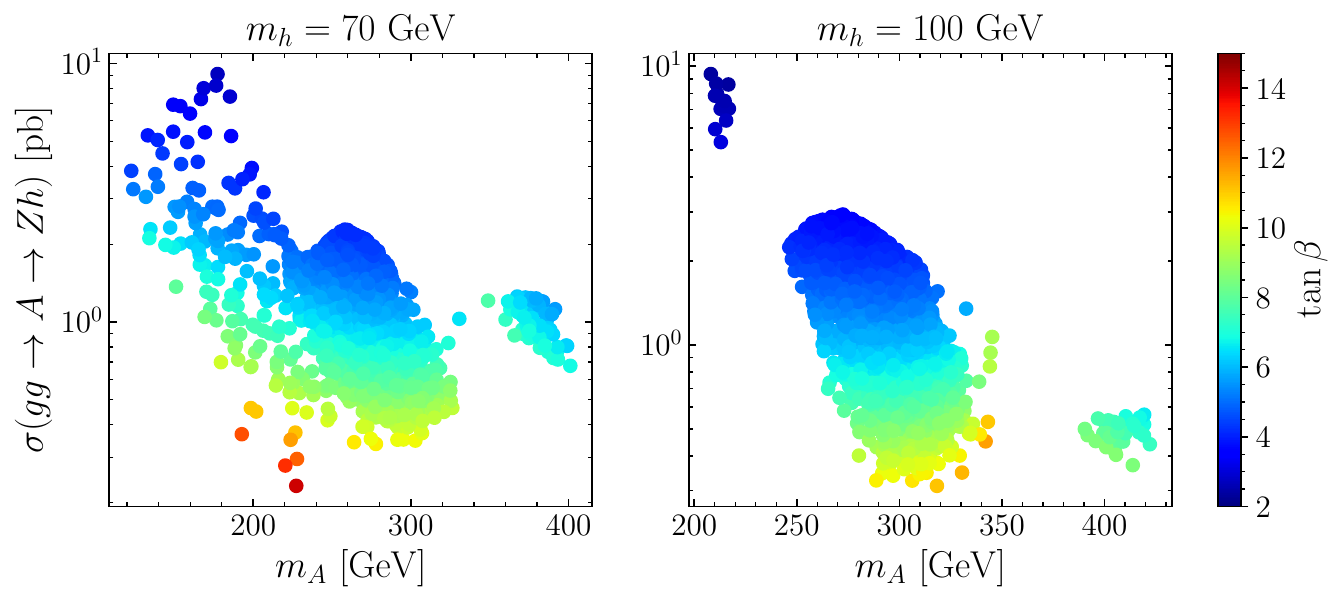}
\caption{
Cross section $\sigma(gg\to A\to Zh)\equiv
\sigma(gg\to A)\times\mathrm{BR}(A\to Zh)$ at
$\sqrt{s}=14~\mathrm{TeV}$ for the SFOEWPT parameter points, as
a function of $m_A$, for $m_h=70\gev$ (left) and $100\gev$
(right).
The color code indicates $\tan\beta$.
}
\label{fig:xs_ggAZh}
\end{figure}

\autoref{fig:xs_ggAZh} shows
$\sigma(gg\to A\to Zh)\equiv\sigma(gg\to A)\times\mathrm{BR}(A\to Zh)$
for the SFOEWPT parameter points.
For most of these points, the large mass splitting between $A$
and $h$ opens the decay $A\to Zh$, which proceeds through the
$ZAh$ coupling.
This coupling is proportional to $\cos(\beta-\alpha)$ and thus
unsuppressed near the IS alignment limit, whereas the fermionic
decays of $A$ are suppressed by $1/\tan^2\beta$.
As a result, $\mathrm{BR}(A\to Zh)\simeq 1$, and the signal rate
is governed by $\sigma(gg\to A)$, which scales as $1/\tan^2\beta$.
Across the SFOEWPT parameter points, the rate ranges from a few
tenths of a picobarn to nearly $10~\mathrm{pb}$, with the
largest values for light pseudoscalars and small $\tan\beta$.
More importantly, at fixed $m_A$ the rate varies by up to a
factor of about 10, reflecting the spread in $\tan\beta$ found
in Sec.~\ref{sec-characteristics-SFOEWPT}.

\begin{figure}[t]
\centering
\includegraphics[width=\textwidth]{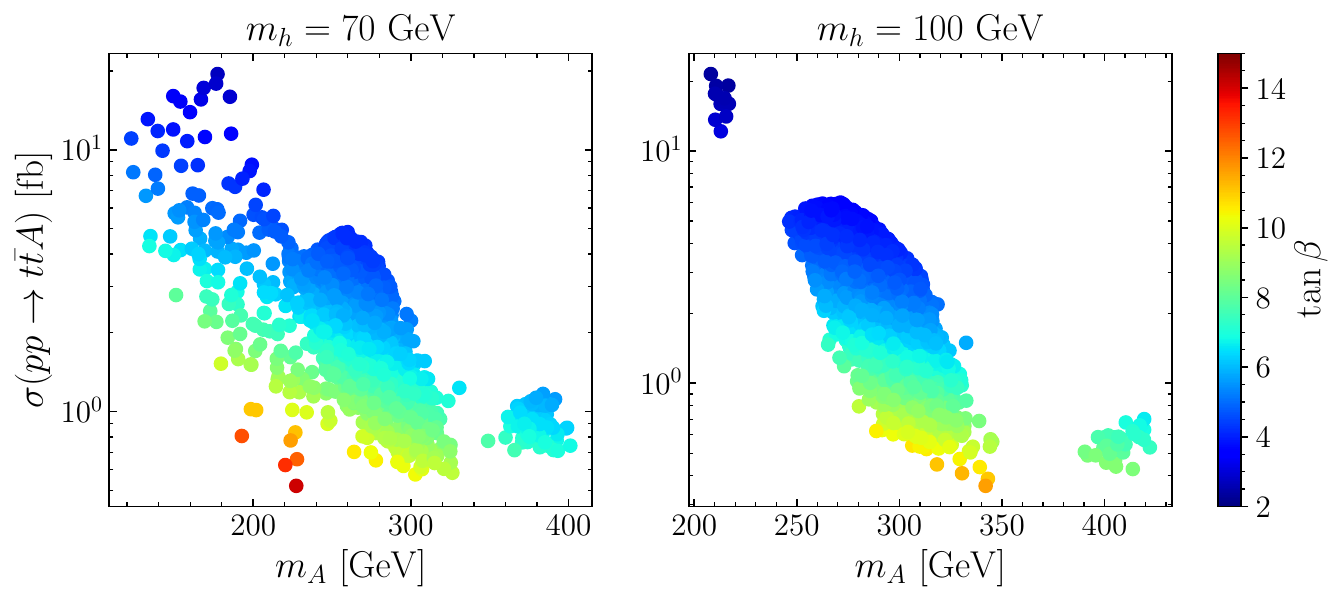}
\caption{
Cross section $\sigma(pp\to t\bar tA)$ at
$\sqrt{s}=14~\mathrm{TeV}$ for the SFOEWPT parameter points, as
a function of $m_A$, for $m_h=70\gev$ (left) and $100\gev$
(right).
The color indicates $\tan\beta$.
}
\label{fig:xs_ttA}
\end{figure}

Associated production of $A$ with a top-quark pair, $pp\to t\bar tA$,
probes the same top Yukawa coupling of $A$ and therefore also
scales as $1/\tan^2\beta$, as shown in \autoref{fig:xs_ttA}.
Its cross section, however, ranges only from about $0.4$ to
$20~\mathrm{fb}$, more than two orders of magnitude below
$\sigma(gg\to A\to Zh)$.

\begin{figure}[t]
\centering
\includegraphics[width=\textwidth]{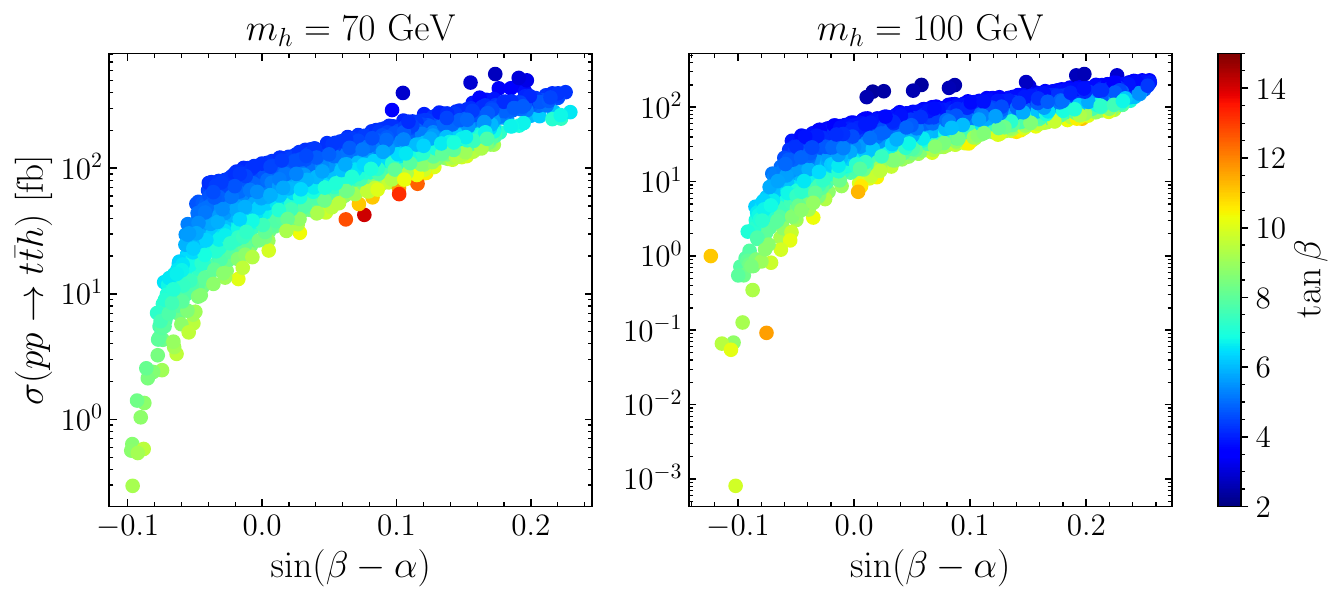}
\caption{
Cross section $\sigma(pp\to t\bar th)$ at
$\sqrt{s}=14~\mathrm{TeV}$ for the SFOEWPT parameter points, as
a function of $\sin(\beta-\alpha)$, for $m_h=70\gev$ (left) and
$100\gev$ (right).
The color indicates $\tan\beta$.
}
\label{fig:xs_tth}
\end{figure}

The light CP-even Higgs boson can be produced in association
with a top-quark pair, $pp\to t\bar th$, as shown in
\autoref{fig:xs_tth}.
We obtain $\sigma(t\bar th)$ by rescaling the SM cross section,
computed with \texttt{MadGraph5\_aMC@NLO} at the same Higgs
mass, by $(\xi^h_f)^2$ in \autoref{eq-Yukawa}.
Unlike the Yukawa couplings of $A$, $\xi^h_f$ depends on both
$\tan\beta$ and $\sin(\beta-\alpha)$, and the cross section
spans several orders of magnitude.
With our convention $\cos(\beta-\alpha)>0$, a positive
$\sin(\beta-\alpha)$ adds constructively to the
$\cos(\beta-\alpha)/\tan\beta$ term, whereas a negative
$\sin(\beta-\alpha)$ cancels it, strongly suppressing the rate
near the fermiophobic limit.
At fixed $\sin(\beta-\alpha)$, the variation in $\tan\beta$
produces an additional spread; in the exact alignment limit,
$\sin(\beta-\alpha)=0$, the cross section scales as
$1/\tan^2\beta$.\footnote{Bottom-quark associated production,
$pp\to b\bar bh$, is rescaled by the same factor $(\xi^h_f)^2$
in Type-I. Its cross section can be comparable to or larger than
that of $t\bar th$ for a light $h$, but the resulting final
states suffer from large QCD backgrounds.}

\begin{figure}[b]
    \centering
    \includegraphics[width=\textwidth]{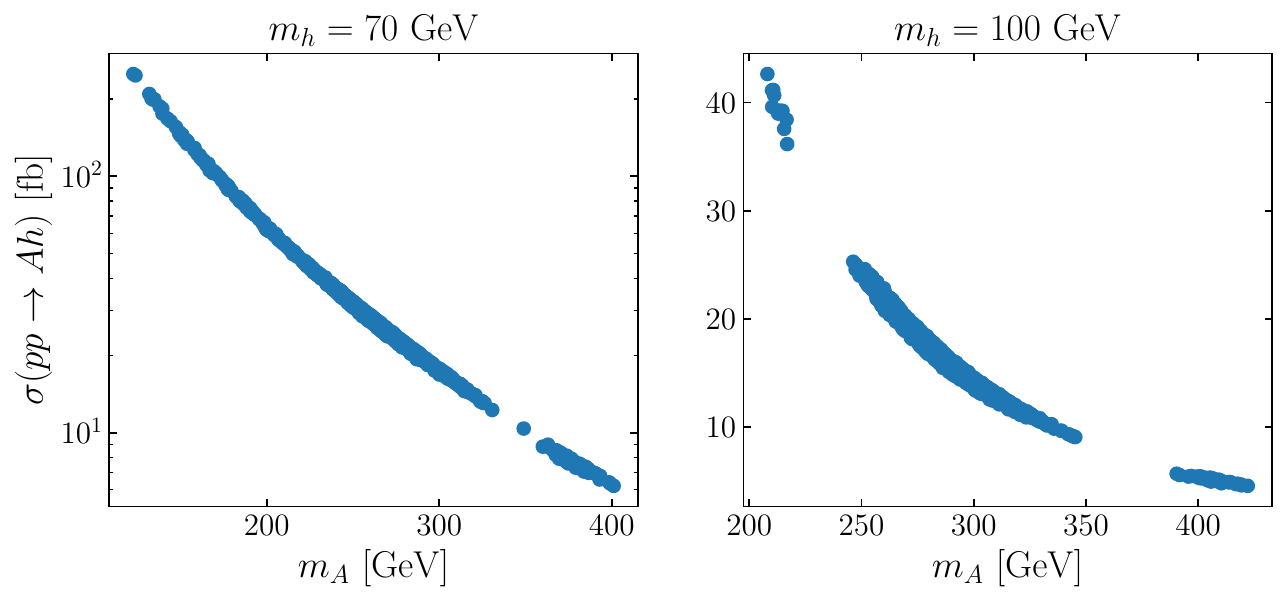}
\caption{
Cross section $\sigma(pp\to Z^*\to Ah)$ at
$\sqrt{s}=14~\mathrm{TeV}$ for the SFOEWPT parameter points, as
a function of $m_A$, for $m_h=70\gev$ (left) and $100\gev$
(right).
The branching ratios of $A$ and $h$ are not included.
}
\label{fig:xs_ppAh}
\end{figure}

The processes discussed so far are driven by Yukawa interactions
and thus depend on $\tan\beta$.
We now turn to the pair production of the BSM Higgs bosons
through gauge interactions, which is insensitive to $\tan\beta$.
The associated production $pp\to Ah$ proceeds dominantly through
$q\bar q\to Z^*\to Ah$ and is governed by the $ZAh$ coupling.
Since $|\sin(\beta-\alpha)|\lesssim 0.26$ for the SFOEWPT
parameter points, $\cos^2(\beta-\alpha)\gtrsim 0.93$, and the
cross section at fixed $m_A$ lies in a narrow band, as shown in
\autoref{fig:xs_ppAh}.
The cross section decreases rapidly with $m_A$ owing to phase-space
suppression, from about $250~\mathrm{fb}$ ($43~\mathrm{fb}$) at
the lightest $m_A$ to about $6~\mathrm{fb}$ ($5~\mathrm{fb}$) at
the heaviest for $m_h=70\gev$ ($100\gev$).
Followed by $A\to Zh$, this process yields the $Zhh$ final
state, which gives access to two light Higgs bosons in a single
event.
It is the LHC counterpart of $e^+e^-\to Ah$ at the ILC, but its
rate is one to two orders of magnitude below
$\sigma(gg\to A\to Zh)$.

\begin{figure}[t]
    \centering
    \includegraphics[width=\textwidth]{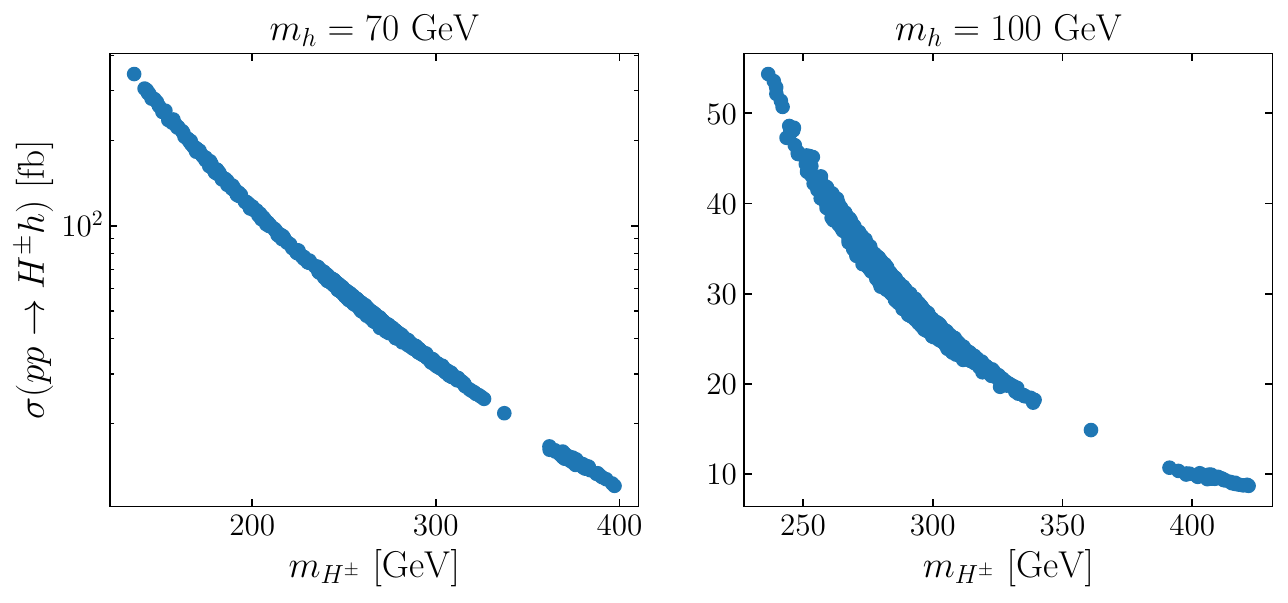}
\caption{
Cross section $\sigma(pp\to H^\pm h)\equiv
\sigma(pp\to H^+h)+\sigma(pp\to H^-h)$ at
$\sqrt{s}=14~\mathrm{TeV}$ for the SFOEWPT parameter points, as
a function of $m_{H^\pm}$, for $m_h=70\gev$ (left) and $100\gev$
(right).
}
\label{fig:xs_pphph}
\end{figure}

Similarly, $pp\to H^\pm h$ proceeds through
$q\bar q'\to W^{\pm*}\to H^\pm h$, with the $W^\mp H^\pm h$
coupling proportional to $\cos(\beta-\alpha)$.
As shown in \autoref{fig:xs_pphph}, the cross section reaches
about $343~\mathrm{fb}$ for $m_h=70\gev$ and $54~\mathrm{fb}$
for $m_h=100\gev$ at the lightest $m_{H^\pm}$, and decreases
rapidly with increasing $m_{H^\pm}$.

\begin{figure}[t]
\centering
\includegraphics[width=\textwidth]{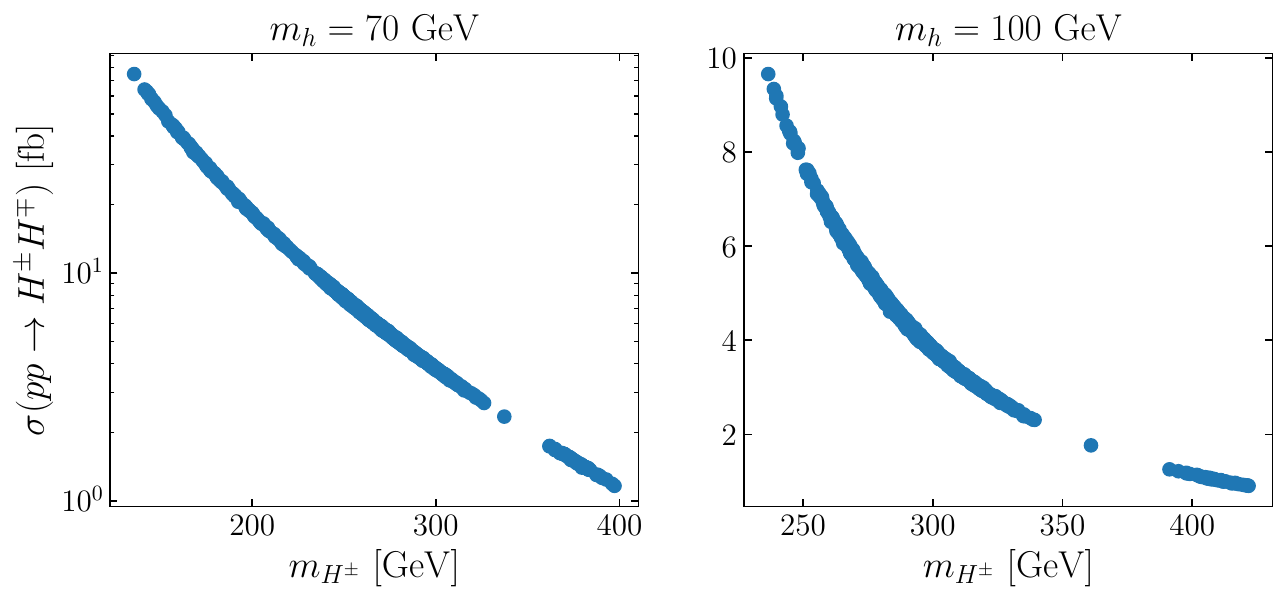}
\caption{
Cross section $\sigma(pp\to H^+H^-)$ at
$\sqrt{s}=14~\mathrm{TeV}$ for the SFOEWPT parameter points, as
a function of $m_{H^\pm}$, for $m_h=70\gev$ (left) and $100\gev$
(right).
}
\label{fig:xs_pphphm}
\end{figure}

Charged Higgs pair production, $pp\to H^+H^-$, proceeds through
$q\bar q\to\gamma^*,Z^*\to H^+H^-$, whose couplings are fixed by
gauge symmetry.
Its cross section therefore depends only on $m_{H^\pm}$ and
falls on a single curve in \autoref{fig:xs_pphphm}, ranging from
about $1$ to $75~\mathrm{fb}$ for $m_h=70\gev$ and from $0.9$ to
$10~\mathrm{fb}$ for $m_h=100\gev$.
The difference between the two panels reflects only the
different $m_{H^\pm}$ ranges of the SFOEWPT parameter points.

Among these processes, $gg\to A\to Zh$ has by far the largest
rate.
For $250\gev\lesssim m_A\lesssim 300\gev$, where most SFOEWPT
parameter points lie, $\sigma(gg\to A\to Zh)$ ranges from about
$0.3$ to $3~\mathrm{pb}$, whereas the electroweak
pair-production cross sections are at most about
$100~\mathrm{fb}$ and $\sigma(t\bar tA)$ is at most a few fb.
We therefore focus on resonant $gg\to A\to Zh$ production.
We investigate two complementary decay modes of $h$:
$h\to b\bar b$, which has the largest branching ratio, and
$h\to\gamma\gamma$, which offers a clean diphoton signature
despite its small branching ratio.
In both cases, we require $Z\to\ell^+\ell^-$ with
$\ell=e,\mu$, yielding the $\ell^+\ell^-b\bar b$ and
$\ell^+\ell^-\gamma\gamma$ final states.

\begin{table}[t]
\centering
\setlength{\tabcolsep}{5pt}
\renewcommand{\arraystretch}{1.3}
\resizebox{\textwidth}{!}{%
\begin{tabular}{l|cccccc|cc}
\hline\hline
 & $m_h$ [GeV] & $m_A$ [GeV] & $m_{H^\pm}$ [GeV] & $\tan\beta$ & $\sin(\beta-\alpha)$ & $m_{12}^2$ [GeV$^2$] & $\Gamma_h$ [GeV] & $\Gamma_A$ [GeV] \\ \hline
\hline
BP1 & 70 & 251 & 267 & 4.81 & $-0.044$ & 468 & $4.82\times10^{-5}$ & 2.29 \\
BP2 & 70 & 260 & 253 & 4.61 & $-0.036$ & 875 & $5.87\times10^{-5}$ & 2.76 \\
BP3 & 70 & 271 & 276 & 5.57 & $-0.047$ & 286 & $3.16\times10^{-5}$ & 3.34 \\
BP4 & 70 & 281 & 276 & 4.86 & $-0.039$ & 486 & $4.98\times10^{-5}$ & 3.95 \\
BP5 & 70 & 291 & 288 & 6.24 & $-0.047$ & 50 & $2.32\times10^{-5}$ & 4.64 \\
BP6 & 70 & 300 & 290 & 6.75 & $-0.060$ & 208 & $1.40\times10^{-5}$ & 5.30 \\
\hline
BP7 & 100 & 251 & 271 & 4.06 & $+0.189$ & 1164 & $4.63\times10^{-4}$ & 1.38 \\
BP8 & 100 & 260 & 283 & 4.13 & $+0.241$ & 774 & $5.64\times10^{-4}$ & 1.73 \\
BP9 & 100 & 270 & 289 & 4.17 & $-0.039$ & 284 & $1.01\times10^{-4}$ & 2.30 \\
BP10 & 100 & 279 & 279 & 3.77 & $-0.045$ & 1639 & $1.20\times10^{-4}$ & 2.77 \\
BP11 & 100 & 290 & 289 & 4.30 & $-0.056$ & 1946 & $7.72\times10^{-5}$ & 3.42 \\
BP12 & 100 & 301 & 323 & 6.82 & $-0.076$ & 926 & $1.24\times10^{-5}$ & 4.15 \\
\hline\hline
\end{tabular}}
\caption{
Model parameters and total widths of $h$ and $A$ for the twelve
benchmark points used in the collider analyses.
All of them realize the SFOEWPT through a one-step transition.
}
\label{tab-benchmarks}
\end{table}

\section{Discovery Prospects for $gg\to A\to Zh$ at the HL-LHC}
\label{sec-analysis-LHC}

\subsection{$pp \to Z b\bar{b}$ mode }
\label{subsec-bb}

In this subsection, we perform a detector-level analysis of the
$Zb\bar b$ mode at the HL-LHC with $\sqrt{s}=14\tev$ and an
integrated luminosity of $3\,\text{ab}^{-1}$ for the twelve
benchmark points in \autoref{tab-benchmarks}.
The signal process is
\begin{equation}
\label{eq-signal-zbb}
gg\to A\to Z h\to \ell^+\ell^- b\bar b, \qquad \ell=e,\mu,
\end{equation}
and the signal cross section is
\begin{equation}
\label{eq-sigma-signal-zbb}
\sigma_{\ell\ell bb} \equiv \sigma(gg\to A)\times\mathrm{BR}(A\to Zh)
\times\mathrm{BR}(Z\to\ell\ell)\times\mathrm{BR}(h\to b\bar b).
\end{equation}
The cross section $\sigma(gg\to A)$ is computed at
next-to-next-to-leading order (NNLO) in QCD with \texttt{SusHi}
version 1.7.0~\cite{Harlander:2012pb,Harlander:2016hcx}, and
the branching ratios with \texttt{HDECAY}, both through
\texttt{ScannerS}.

Signal events are generated at leading order with
\texttt{MadGraph5\_aMC@NLO} version 3.5.12~\cite{Alwall:2014hca}
and the NNPDF23\_lo\_as\_0130\_qed parton distribution
functions~\cite{Ball:2012cx}.
The total widths of $h$ and $A$ are taken from
\autoref{tab-benchmarks}; both are well below the detector
resolution, so the line shapes do not affect the analysis.
For each benchmark point, we generate $10^5$ events without
generator-level cuts.
Parton showering and hadronization are performed with
\texttt{Pythia} version 8.316~\cite{Bierlich:2022pfr}, followed
by fast detector simulation with \texttt{Delphes} version
3.5.0~\cite{deFavereau:2013fsa} using the HL-LHC detector card,
\texttt{delphes\_card\_HLLHC.tcl}.
Jets are clustered from particle-flow objects with the
anti-$k_T$ algorithm~\cite{Cacciari:2008gp} with $R=0.4$, as
implemented in \texttt{FastJet}~\cite{Cacciari:2011ma}.
A jet with $|\eta|<2.5$ is $b$-tagged with an efficiency of
75\%, with mistagging rates of 10\% for $c$-jets and 1\% for
light-flavor jets.

\begin{table}[t]
\centering
\setlength{\tabcolsep}{5pt}
\renewcommand{\arraystretch}{1.2}
\begin{tabular}{c|c|c|c|c|c}
\hline\hline
process & decay & $K$-factor & Order & $\sigma\times K$ [fb] & $N_{\rm gen}$ \\ \hline
$Z$+jets & $Z\to\ell\ell$ & 1.23 & NLO~\cite{Kim:2024ppt} & $1.80\times10^{6}$ & $10^7$ \\
$t\bar t$ & $t\to bW,\,W\to\ell\nu$ & 1.72 & aN$^3$LO~\cite{Kidonakis:2022hfa} & $3.00\times10^{4}$ & $10^6$ \\
$t\bar t Z$ & -- & 1.51 & NLO~\cite{Kim:2024ppt} & ~$1.07\times10^{3}$~ & ~$3\times10^5$~ \\
$ZW$ & $Z\to\ell\ell,\,W\to jj$ & 2.04 & NNLO~\cite{Grazzini:2016swo} & $1.01\times10^{3}$ & $10^5$ \\
EW $Z$+jets & $Z\to\ell\ell$ & 1.10 & NLO~\cite{Oleari:2003tc} & $8.49\times10^{2}$ & $3\times10^5$ \\
$ZZ$ & $Z\to\ell\ell,\,Z\to jj$ & 1.72 & NNLO~\cite{Cascioli:2014yka} & $7.68\times10^{2}$ & $3\times10^5$ \\
$tZj$ & $t\to bW,\,W\to jj,\,Z\to\ell\ell$ & 1.24 & aNNLO~\cite{Kidonakis:2023uav} & $2.20\times10^{1}$ & $10^5$ \\
$ZH$ & $Z\to\ell\ell,\,H\to b\bar b$ & 1.19 & NLO~\cite{Kim:2024ppt} & $1.82\times10^{1}$ & $10^5$ \\
\hline\hline
\end{tabular}
\caption{
Background processes in the $Zb\bar b$ analysis at the HL-LHC
with $\sqrt{s}=14\tev$: the decay modes included in event
generation ($\ell=e,\mu$), the $K$-factors with their
perturbative orders, the cross sections multiplied by the
$K$-factors after the generator-level cuts, and the numbers of
generated events.
For $Z$+jets, the cross section is that after merging, and
$N_{\rm gen}$ is the number of events before merging.
}
\label{tab-backgrounds-zbb}
\end{table}

The SM backgrounds that yield two opposite-sign same-flavor
charged leptons and two $b$-tagged jets are listed in
\autoref{tab-backgrounds-zbb}.
All backgrounds are generated at leading order with
\texttt{MadGraph5\_aMC@NLO} in the five-flavor scheme, with
$p_T^j>20\gev$, $p_T^\ell>10\gev$, $|\eta_j|<5$,
$|\eta_\ell|<2.5$, and $\Delta R>0.4$ between all jets and
leptons, including decay products.
The only exception is $t\bar tZ$, which is generated without
generator-level cuts.
They are processed with the same shower and detector simulation
as the signal and rescaled by the $K$-factors in
\autoref{tab-backgrounds-zbb}.
The dominant backgrounds are $Z$+jets and $t\bar t$.
The $Z$+jets background is the production of a $Z$ boson in
association with jets through strong interactions, at
$\mathcal{O}(\alpha_s^n\alpha^2)$ for $n$ additional partons.
We generate it with up to two additional partons, which are
merged using the MLM scheme~\cite{Alwall:2007fs} with a
matching scale of $30\gev$.
For this $Z$+jets sample, only $\Delta R(\ell,\ell)>0.4$ is imposed as a
separation cut, and $6.2\times10^6$ of the $10^7$ generated
events remain after merging.
The $t\bar t$ background is top-quark pair production in which
both $W$ bosons decay leptonically.
The EW $Z$+jets background, the purely electroweak production of a
$Z$ boson and two jets at $\mathcal{O}(\alpha^4)$, receives two
kinds of contributions: vector boson fusion (VBF) diagrams, in
which two $W$ bosons fuse into the $Z$ boson, and bremsstrahlung
diagrams, in which the $Z$ boson is radiated from a quark line in
electroweak quark--quark
scattering~\cite{CMS:2013fqx,ATLAS:2014sjq,CMS:2014sip,CMS:2017dmo,ATLAS:2020nzk}.
The two contributions cannot be separated because of the strong
destructive interference between them that originates from gauge
cancellations~\cite{CMS:2013fqx,ATLAS:2014sjq,CMS:2014sip,CMS:2017dmo}.
The other electroweak diagrams, in which the two jets originate
from the decay of a $W$, $Z$, or Higgs boson, are generated
separately as the $ZW$, $ZZ$, and $ZH$ backgrounds.
The remaining backgrounds are $t\bar t Z$ and $tZj$.

With the signal and background samples in hand, we first select
events with the $\ell^+\ell^-b\bar b$ final state:
\begin{enumerate}[label=(\roman*)]
\item exactly two charged leptons (electrons or muons) of the
same flavor and opposite charge, each with $p_T>10\gev$ and
$|\eta|<2.5$;
\item at least two $b$-tagged jets with $p_T>25\gev$ and
$|\eta|<2.5$, the two leading of which are taken as the decay
products of $h$.
\end{enumerate}
The basic selection retains 9\% to 14\% of the signal events.
As shown in the first row of \autoref{tab-cutflow-zbb}, the
background after the basic selection exceeds the signal by a
factor of about 300 to 500, dominated by $t\bar t$
($9.7\times10^6$ events) and $Z$+jets ($3.9\times10^6$ events).

\begin{figure}[t]
\centering
\includegraphics[width=\textwidth]{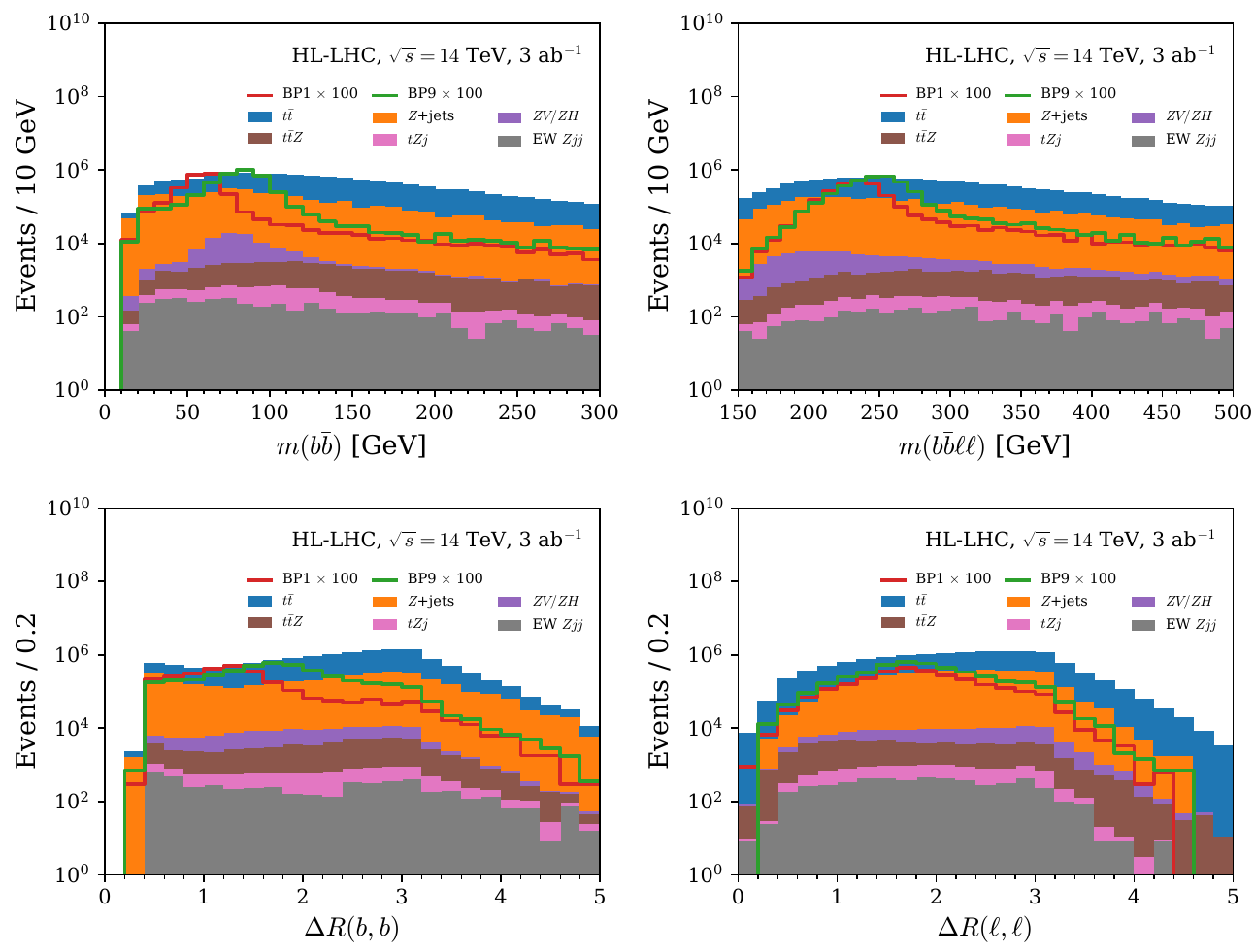}
\caption{
Distributions of $m(b\bar b)$ (upper left), $m(b\bar b\ell\ell)$
(upper right), $\Delta R(b,b)$ (lower left), and
$\Delta R(\ell,\ell)$ (lower right) after the basic selection.
The signal is shown for BP1 ($m_h=70\gev$, $m_A=251\gev$; red
solid line) and BP9 ($m_h=100\gev$, $m_A=270\gev$; green solid
line), scaled up by a factor of 100, and the backgrounds are
stacked.
$ZV$ denotes $ZZ$ and $ZW$ production with $Z\to\ell\ell$ and
$V\to jj$ ($V=W,Z$), stacked together with $ZH$.
All distributions show the expected numbers of events at the
HL-LHC with $\sqrt{s}=14\tev$ and an integrated luminosity of
$3\,\text{ab}^{-1}$.
}
\label{fig-kin-zbb}
\end{figure}

\autoref{fig-kin-zbb} shows, for BP1 and BP9 after the basic
selection, the distributions of four key kinematic variables:
the invariant mass $m(b\bar b)$ of the two leading $b$-tagged
jets, which reconstructs $m_h$; the invariant mass
$m(b\bar b\ell\ell)$ of the two $b$-jets and the two leptons,
which reconstructs $m_A$; and the angular separations
$\Delta R(b,b)$ and $\Delta R(\ell,\ell)$ between the two
$b$-jets and between the two leptons, where
$\Delta R=\sqrt{(\Delta\eta)^2+(\Delta\phi)^2}$.
The signal $m(b\bar b)$ distribution is broadened and shifted
below $m_h$, peaking around $60\gev$ ($80\gev$) for
$m_h=70\gev$ ($100\gev$), owing to neutrinos from semileptonic
$B$-hadron decays and final-state radiation outside the jet
cone.
For the same reason, the reconstructed $m(b\bar b\ell\ell)$
peaks slightly below $m_A$, with a tail toward lower values.
The background distributions of both invariant masses, by
contrast, are broad.

The angular separations provide further discrimination.
Since $A$ is produced nearly at rest and decays into two
relatively heavy particles, $Z$ and $h$ recoil against each
other with modest momenta, so that the decay products of each
are well separated but not back to back.
As a result, the signal $\Delta R(b,b)$ distribution peaks around
1.3 for BP1 and 1.7 for BP9, and the $\Delta R(\ell,\ell)$
distribution peaks around 1.7 for both, whereas the backgrounds peak
around $\Delta R\simeq 3$.
The larger $\Delta R(b,b)$ for BP9 reflects the heavier $h$,
while the $Z$ boson has similar momenta in the two cases.

Based on these distributions, we apply the following cuts in
sequence:
\begin{enumerate}[label=(\roman*)]
\item $\slashed{E}_T<60\gev$, which suppresses the dileptonic
$t\bar t$ background;
\item the $Z$ mass window $|m(\ell\ell)-m_Z|<0.1\,m_Z$;
\item the $h$ mass window $55<m(b\bar b)<75\gev$ for
$m_h=70\gev$ and $80<m(b\bar b)<105\gev$ for $m_h=100\gev$;
\item the $A$ mass window
$m_A-30\gev<m(b\bar b\ell\ell)<m_A+5\gev$;
\item $\Delta R(\ell,\ell)<2.6$, together with
$\Delta R(b,b)<2.0$ for $m_h=70\gev$ and $\Delta R(b,b)<2.2$ for
$m_h=100\gev$.
\end{enumerate}
The $m(b\bar b)$ and $m(b\bar b\ell\ell)$ windows are asymmetric
around the true masses to follow the shifted peaks and the
low-mass tails in \autoref{fig-kin-zbb}.
For a given $m_h$, the same cuts are applied to all six
benchmark points, with the $m(b\bar b\ell\ell)$ window placed
relative to each $m_A$.
The looser $\Delta R(b,b)$ cut for $m_h=100\gev$ reflects the
wider opening angle of the heavier $h$, which has both a larger
mass and a smaller momentum in the rest frame of $A$.

The significance is evaluated with the Asimov formula including
a background uncertainty $\Delta_B$~\cite{Cowan:2010js},
\begin{equation}
\label{eq-significance-sys}
\mathcal{S}=\sqrt{2\left[(N_S+N_B)\ln\frac{(N_S+N_B)(N_B+\Delta_B^2)}{N_B^2+(N_S+N_B)\Delta_B^2}
-\frac{N_B^2}{\Delta_B^2}\ln\left(1+\frac{\Delta_B^2 N_S}{N_B(N_B+\Delta_B^2)}\right)\right]},
\end{equation}
where $N_S$ and $N_B$ are the expected numbers of signal and
background events.
We assume a 5\% systematic uncertainty on the background,
$\Delta_B=0.05\,N_B$.

\begin{table}[t]
\centering
\setlength{\tabcolsep}{4pt}
\renewcommand{\arraystretch}{1.25}
\resizebox{\textwidth}{!}{%
\begin{tabular}{l|c|cccccc|c|c}
\hline\hline
\multicolumn{10}{c}{HL-LHC, $\sqrt{s}=14\tev$, $3\,\text{ab}^{-1}$, background uncertainty 5\%} \\
\hline
selection & $N_S$ & $Z$+jets & $t\bar t$ & $ZV/ZH$ & $t\bar t Z$ & EW $Z$+jets & $tZj$ & total $N_B$ & $\mathcal{S}^{5\%}$ \\
\hline\hline
\multicolumn{10}{l}{BP1 ($m_h=70\gev$, $m_A=251\gev$)} \\
\hline
basic selection & $2.76\times10^{4}$ & $3.92\times10^{6}$ & $9.70\times10^{6}$ & $7.42\times10^{4}$ & $4.95\times10^{4}$ & $5.27\times10^{3}$ & $6.75\times10^{3}$ & $1.38\times10^{7}$ & 0.04 \\
$\slashed{E}_T<60\gev$ & $2.62\times10^{4}$ & $3.74\times10^{6}$ & $4.22\times10^{6}$ & $7.15\times10^{4}$ & $2.70\times10^{4}$ & $4.77\times10^{3}$ & $6.09\times10^{3}$ & $8.06\times10^{6}$ & 0.06 \\
$|m(\ell\ell)-m_Z|<0.1\,m_Z$ & $2.37\times10^{4}$ & $3.44\times10^{6}$ & $5.20\times10^{5}$ & $6.59\times10^{4}$ & $2.02\times10^{4}$ & $4.39\times10^{3}$ & $5.57\times10^{3}$ & $4.05\times10^{6}$ & 0.12 \\
$55<m(b\bar b)<75\gev$ & $1.20\times10^{4}$ & $4.55\times10^{5}$ & $4.58\times10^{4}$ & $2.11\times10^{4}$ & $1.56\times10^{3}$ & $4.67\times10^{2}$ & $5.59\times10^{2}$ & $5.25\times10^{5}$ & 0.45 \\
$m_A-30<m(b\bar b\ell\ell)<m_A+5\gev$ & $9.76\times10^{3}$ & $6.94\times10^{4}$ & $1.53\times10^{4}$ & $3.17\times10^{3}$ & $2.90\times10^{2}$ & $6.79\times10^{1}$ & $9.03\times10^{1}$ & $8.83\times10^{4}$ & 2.13 \\
$\Delta R(b,b)<2.0$, $\Delta R(\ell,\ell)<2.6$ & $7.89\times10^{3}$ & $3.21\times10^{4}$ & $1.25\times10^{4}$ & $1.87\times10^{3}$ & $2.04\times10^{2}$ & $4.24\times10^{1}$ & $4.02\times10^{1}$ & $4.67\times10^{4}$ & 3.19 \\
\hline\hline
\multicolumn{10}{l}{BP9 ($m_h=100\gev$, $m_A=270\gev$)} \\
\hline
basic selection & $4.29\times10^{4}$ & $3.92\times10^{6}$ & $9.70\times10^{6}$ & $7.42\times10^{4}$ & $4.95\times10^{4}$ & $5.27\times10^{3}$ & $6.75\times10^{3}$ & $1.38\times10^{7}$ & 0.06 \\
$\slashed{E}_T<60\gev$ & $4.07\times10^{4}$ & $3.74\times10^{6}$ & $4.22\times10^{6}$ & $7.15\times10^{4}$ & $2.70\times10^{4}$ & $4.77\times10^{3}$ & $6.09\times10^{3}$ & $8.06\times10^{6}$ & 0.10 \\
$|m(\ell\ell)-m_Z|<0.1\,m_Z$ & $3.72\times10^{4}$ & $3.44\times10^{6}$ & $5.20\times10^{5}$ & $6.59\times10^{4}$ & $2.02\times10^{4}$ & $4.39\times10^{3}$ & $5.57\times10^{3}$ & $4.05\times10^{6}$ & 0.18 \\
$80<m(b\bar b)<105\gev$ & $1.66\times10^{4}$ & $5.65\times10^{5}$ & $7.64\times10^{4}$ & $2.30\times10^{4}$ & $2.67\times10^{3}$ & $4.67\times10^{2}$ & $1.01\times10^{3}$ & $6.69\times10^{5}$ & 0.49 \\
$m_A-30<m(b\bar b\ell\ell)<m_A+5\gev$ & $1.36\times10^{4}$ & $1.01\times10^{5}$ & $2.14\times10^{4}$ & $3.35\times10^{3}$ & $3.97\times10^{2}$ & $1.10\times10^{2}$ & $1.71\times10^{2}$ & $1.27\times10^{5}$ & 2.06 \\
$\Delta R(b,b)<2.2$, $\Delta R(\ell,\ell)<2.6$ & $9.27\times10^{3}$ & $3.73\times10^{4}$ & $1.32\times10^{4}$ & $1.71\times10^{3}$ & $1.29\times10^{2}$ & $1.70\times10^{1}$ & $6.85\times10^{1}$ & $5.24\times10^{4}$ & 3.33 \\
\hline\hline
\end{tabular}}
\caption{
Cut flow for BP1 ($m_h=70\gev$) and BP9 ($m_h=100\gev$) in the
$Zb\bar b$ analysis at the HL-LHC with $\sqrt{s}=14\tev$ and
$3\,\text{ab}^{-1}$.
Each row shows the expected numbers of events after the cuts
are applied cumulatively, from the basic selection down to that
row, for the signal ($N_S$), the individual backgrounds, and the
total background ($N_B$), together with the significance
$\mathcal{S}^{5\%}$ for a 5\% background systematic uncertainty.
}
\label{tab-cutflow-zbb}
\end{table}

\autoref{tab-cutflow-zbb} presents the cut flow for BP1 and BP9,
with the cuts applied cumulatively in the order listed above.
The $\slashed{E}_T$ cut removes more than half of the $t\bar t$
background, and the subsequent $m(\ell\ell)$ window reduces it by
another factor of eight, leaving $Z$+jets as the dominant
background.
The $m(b\bar b)$ and $m(b\bar b\ell\ell)$ windows are the most
effective: relative to the events passing the $m(\ell\ell)$
window, they reduce the total background by a factor of about
46 (32) for BP1 (BP9) while retaining 41\% (37\%) of the signal.
The final $\Delta R$ cuts improve the signal-to-background ratio
by another factor of 1.5 (1.7).
After all cuts, the significance reaches $\mathcal{S}=3.19$ for
BP1 and $3.33$ for BP9.

The cut-based analysis thus yields significances only slightly
above $3\sigma$, short of the discovery level.
Since the rectangular cuts treat each kinematic variable
separately, we also perform a multivariate analysis that
exploits the correlations among them, using boosted decision
trees (BDTs) implemented in the \texttt{XGBoost}
framework~\cite{Chen:2016btl}.
For each benchmark point, a BDT classifier is trained on the
events passing the basic selection with 26 input variables:
\begin{equation}
\label{eq-bdt-input-lhc}
\begin{aligned}
&p_T(b_i),\ \eta(b_i),\ p_T(\ell_i),\ \eta(\ell_i) \quad (i=1,2),\\
&\slashed{E}_T,\ \Delta R(b,b),\ \Delta R(\ell,\ell),\ \Delta R(b\bar b,\ell\ell),\ \Delta\phi(\slashed{E}_T,b\bar b),\ \Delta\phi(\slashed{E}_T,\ell\ell),\\
&m(X),\ E(X),\ p_T(X),\ \eta(X) \quad (X=b\bar b,\ \ell\ell,\ b\bar b\ell\ell),
\end{aligned}
\end{equation}
where $b_{1,2}$ and $\ell_{1,2}$ are the two $b$-jets and the
two leptons ordered in $p_T$.
The backgrounds are weighted by their cross sections in the
training.
To avoid any bias from evaluating the classifier on its own
training sample, we adopt a five-fold scheme, in which the
simulated events 
passing the basic selection (9,219 to 13,860 signal events for each
benchmark point and 155,387 background events) are split into five
subsets of equal size.
Each subset serves in turn as the evaluation sample (20\% of the
events); of the other four, three (60\%) are used for training
and one (20\%) for determining the working point, defined as the
cut on the BDT score that maximizes $\mathcal{S}$.
The expected numbers of events are then summed over the five
subsets, so that every event is scored by a classifier that was
not trained on it.

\begin{figure}[t]
\centering
\includegraphics[width=\textwidth]{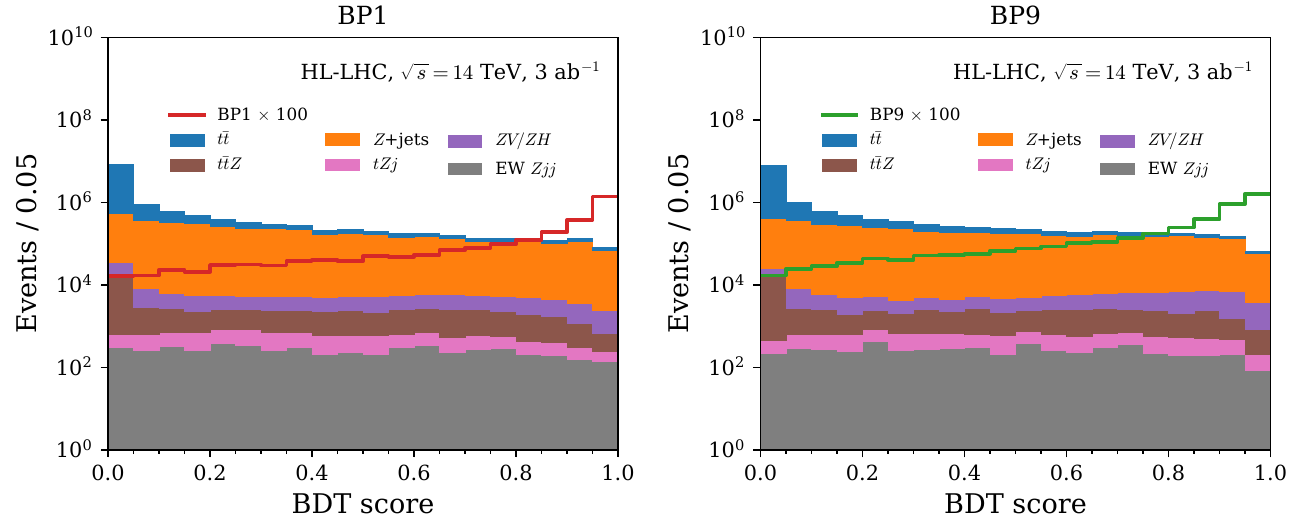}
\caption{
BDT score distributions for BP1 (left) and BP9 (right) for the
events passing the basic selection in the $Zb\bar b$ analysis.
The signal (solid line) is scaled up by a factor of 100, and the
backgrounds are stacked.
All distributions show the expected numbers of events at the
HL-LHC with $\sqrt{s}=14\tev$ and an integrated luminosity of
$3\,\text{ab}^{-1}$.
}
\label{fig-bdt-zbb}
\end{figure}

\autoref{fig-bdt-zbb} shows the BDT score distributions for BP1
and BP9.
The signal is concentrated near a score of one and the
$t\bar t$ background near zero, whereas the $Z$+jets background
is spread over the whole range.
Since $Z$+jets shares the resonant $Z\to\ell\ell$ decay and can
produce $b\bar b$ pairs with an invariant mass close to $m_h$, a
non-negligible part of it remains at high BDT scores.
Although \autoref{fig-bdt-zbb} shows only BP1 and BP9, we
evaluate the classifier performance for all twelve benchmark
points.
The area under the receiver operating characteristic curve,
denoted AUC, ranges from 0.95 to 0.98, with a somewhat weaker
separation for $m_h=100\gev$: at $m_A\simeq 251\gev$, for
example, the AUC is 0.965 for BP1 and 0.954 for BP7.
This difference arises because, for $m_h=100\gev$, two key input
variables of the classifier, $m(b\bar b)$ and $\Delta R(b,b)$,
overlap more with the backgrounds.
First, the signal $m(b\bar b)$ peaks around $80\gev$, close to
the maximum of the background $m(b\bar b)$ distribution, whereas
for $m_h=70\gev$ it peaks around $60\gev$, below the background
maximum.
Second, at fixed $m_A$, $h$ and $Z$ have smaller momenta in the
rest frame of $A$ for $m_h=100\gev$ than for $m_h=70\gev$, so
that the signal $\Delta R(b,b)$ distribution lies at larger
values, closer to the $t\bar t$ and $Z$+jets distributions, which
peak around $\Delta R\simeq 3$.

\begin{table}[t]
\centering
\setlength{\tabcolsep}{6pt}
\renewcommand{\arraystretch}{1.3}
\begin{tabular}{l|cc|ccc|ccc}
\hline\hline
\multicolumn{9}{c}{$Zb\bar b$ mode: $gg\to A\to Zh\to\ell^+\ell^-b\bar b$} \\
\multicolumn{9}{c}{HL-LHC, $\sqrt{s}=14\tev$, $3\,\text{ab}^{-1}$, background uncertainty 5\%} \\
\hline
 &  &  & \multicolumn{3}{c|}{cut-based} & \multicolumn{3}{c}{BDT} \\
 & $m_h$ & $m_A$ & $N_S$ & $N_B$ & $\mathcal{S}^{5\%}$ & $N_S$ & $N_B$ & $\mathcal{S}^{5\%}$ \\
\hline
BP1 & 70 & 251 & $7.89\times10^{3}$ & $4.67\times10^{4}$ & 3.19 & $9.50\times10^{3}$ & $3.18\times10^{4}$ & 5.44 \\
BP2 & 70 & 260 & $9.27\times10^{3}$ & $4.63\times10^{4}$ & 3.75 & $1.08\times10^{4}$ & $2.72\times10^{4}$ & 7.05 \\
BP3 & 70 & 271 & $6.77\times10^{3}$ & $4.40\times10^{4}$ & 2.92 & $8.08\times10^{3}$ & $3.26\times10^{4}$ & 4.57 \\
BP4 & 70 & 281 & $8.87\times10^{3}$ & $3.86\times10^{4}$ & 4.27 & $1.06\times10^{4}$ & $2.88\times10^{4}$ & 6.60 \\
BP5 & 70 & 291 & $5.72\times10^{3}$ & $3.46\times10^{4}$ & 3.12 & $6.24\times10^{3}$ & $2.47\times10^{4}$ & 4.66 \\
BP6 & 70 & 300 & $5.13\times10^{3}$ & $3.00\times10^{4}$ & 3.23 & $6.29\times10^{3}$ & $3.13\times10^{4}$ & 3.76 \\
\hline
BP7 & 100 & 251 & $7.75\times10^{3}$ & $4.63\times10^{4}$ & 3.16 & $1.03\times10^{4}$ & $3.20\times10^{4}$ & 5.84 \\
BP8 & 100 & 260 & $8.09\times10^{3}$ & $5.02\times10^{4}$ & 3.05 & $9.60\times10^{3}$ & $3.34\times10^{4}$ & 5.25 \\
BP9 & 100 & 270 & $9.27\times10^{3}$ & $5.24\times10^{4}$ & 3.33 & $9.83\times10^{3}$ & $2.97\times10^{4}$ & 5.96 \\
BP10 & 100 & 279 & $1.16\times10^{4}$ & $4.77\times10^{4}$ & 4.51 & $1.46\times10^{4}$ & $2.98\times10^{4}$ & 8.49 \\
BP11 & 100 & 290 & $9.54\times10^{3}$ & $4.31\times10^{4}$ & 4.12 & $1.32\times10^{4}$ & $3.37\times10^{4}$ & 6.94 \\
BP12 & 100 & 301 & $4.08\times10^{3}$ & $3.93\times10^{4}$ & 2.00 & $4.96\times10^{3}$ & $2.78\times10^{4}$ & 3.36 \\
\hline\hline
\end{tabular}
\caption{
Expected numbers of signal and background events in the
$Zb\bar b$ mode ($\ell^+\ell^-b\bar b$ final state) at the HL-LHC
with $3\,\text{ab}^{-1}$ after the cut-based selection and at the
BDT working point, with the corresponding significances for a
5\% background systematic uncertainty, for the twelve benchmark
points.
The masses $m_h$ and $m_A$ are given in GeV.
}
\label{tab-results-zbb}
\end{table}

\autoref{tab-results-zbb} summarizes, for all twelve benchmark
points, the expected numbers of signal and background events
after all cuts in the cut-based analysis and at the working
point in the BDT analysis, together with the corresponding
significances for a 5\% background systematic uncertainty.
The cut-based analysis yields $\mathcal{S}^{5\%}=2.00$ to $4.51$, so
that none of the benchmark points reaches the $5\sigma$ discovery
level.
The BDT analysis improves the significance for all benchmark
points, to $\mathcal{S}^{5\%}=3.36$ to $8.49$, and eight of the twelve
exceed $5\sigma$; BP3, BP5, BP6, and BP12 remain below.
Since $N_B\gtrsim 2.5\times10^4$ in both analyses, the
significance is limited by the background systematic
uncertainty, $\mathcal{S}\approx N_S/(0.05\,N_B)$, and the BDT
gains mainly by improving the signal-to-background ratio.
Within each $m_h$, the significance is largely driven by
$\sigma(gg\to A)\propto\cot^2\beta$, while the signal efficiency
increases with $m_A$.
The lowest BDT significances are found for BP6 and BP12, which
have the largest $\tan\beta$, about 6.8; BP12 remains below
$3\sigma$ in the cut-based analysis and reaches
$\mathcal{S}=3.36$ in the BDT analysis.
At the same $m_A$, the SFOEWPT parameter points extend up to
$\tan\beta\simeq 10$ (see \autoref{fig-mA-tb}), where
$\sigma(gg\to A)$ is smaller by a further factor of about two,
which would roughly halve the significance.
Moreover, the benchmark points were chosen with relatively large
$\sigma(gg\to A\to Zh)$ (Sec.~\ref{sec-cross-sections-LHC}), so
these results represent optimistic cases.
A large portion of the SFOEWPT parameter space therefore remains beyond
the reach of the HL-LHC in this channel.
This limitation motivates the study at the ILC in
Sec.~\ref{sec-analysis-ILC}, where the production cross section
of $A$ does not depend on $\tan\beta$.

\subsection{$pp \to Z \gamma\gamma$ mode}
\label{subsec-rr}

We now analyze the $Z\gamma\gamma$ mode for the same twelve
benchmark points and the same HL-LHC setup as in the $Zb\bar b$
analysis.
The signal process is
\begin{equation}
\label{eq-signal-zgaga}
gg\to A\to Zh\to\ell^+\ell^-\gamma\gamma,\qquad \ell=e,\mu.
\end{equation}
Although the small $\mathrm{BR}(h\to\gamma\gamma)$ reduces the
signal yield, this final state provides a clean experimental
signature with excellent mass resolution.
The signal cross section is
\begin{equation}
\label{eq-sigma-signal-zgaga}
\sigma_{\ell\ell\gamma\gamma} \equiv \sigma(gg\to A)\times\mathrm{BR}(A\to Zh)
\times\mathrm{BR}(Z\to\ell\ell)\times\mathrm{BR}(h\to\gamma\gamma),
\end{equation}
with $\sigma(gg\to A)$ and the branching ratios obtained as in
Sec.~\ref{subsec-bb}.
Unlike $\mathrm{BR}(h\to b\bar b)$, $\mathrm{BR}(h\to\gamma\gamma)$
varies strongly among the benchmark points, from about $1.23 \times  10^{-4}$ to $3.66 \times 10^{-3}$,
and is largest for BP6 and BP12, which lie closest to the
fermiophobic limit.

The irreducible backgrounds are $pp\to Z\gamma\gamma$ and
$pp\to ZH$ with $H\to\gamma\gamma$.
The reducible backgrounds are $t\bar t\gamma\gamma$, $Z\gamma j$,
and $Z$+jets.
The $t\bar t\gamma\gamma$ background with dileptonic top decays
yields an opposite-sign lepton pair and two photons, accompanied
by $b$-jets and missing transverse energy.
In the $Z\gamma j$ and $Z$+jets backgrounds, one or two jets are
misidentified as photons, respectively.
The $Z$+jets sample is generated with up
to two additional partons and merged in the MLM
scheme~\cite{Alwall:2007fs}.
A constant jet-to-photon fake rate of
$\epsilon_{j\to\gamma}=10^{-3}$~\cite{Anger:2012fcj} is applied
to each jet in the $Z\gamma j$ and $Z$+jets backgrounds.

All signal and background samples are generated and simulated
as in Sec.~\ref{subsec-bb}.
For each benchmark point, $1.5\times10^{5}$ signal events are
generated without generator-level cuts.
The backgrounds are generated with $p_T^j>20\gev$,
$p_T^{\gamma,\ell}>10\gev$, $|\eta_j|<5$, and
$|\eta_{\gamma,\ell}|<2.5$, together with $\Delta R>0.4$ for all
pairs of jets, photons, and charged leptons; their cross sections
after these cuts and their $K$-factors are listed in
\autoref{tab-backgrounds-zgaga}.

\begin{table}[t]
\centering
\setlength{\tabcolsep}{5pt}
\renewcommand{\arraystretch}{1.2}
\begin{tabular}{c|c|c|c|c|c}
\hline\hline
process & decay & $K$-factor & Order & ~$\sigma\times K$ [fb]~ & $N_{\rm gen}$ \\ \hline
$Z\gamma\gamma$ & $Z\to\ell\ell$ & 1.51 & NLO~\cite{Alwall:2014hca} & $9.31$ & $5\times10^5$ \\
$ZH$ & $Z\to\ell\ell,\,H\to\gamma\gamma$ & 1.19 & NLO~\cite{Alwall:2014hca} & $0.04$ & $2.5\times10^5$ \\
$t\bar t\gamma\gamma$ & $t\to\ell^+\nu b,\,\bar t\to\ell^-\bar\nu\bar b$ & 1.35 & NLO~\cite{Alwall:2014hca} & $0.58$ & $2.5\times10^5$ \\
$Z\gamma j$ & $Z\to\ell\ell$ & 1.47 & NLO~\cite{Alwall:2014hca} & $2.04\times10^{3}$ & $10^6$ \\
~$Z$+jets~ & $Z\to\ell\ell$ & 1.23 & NLO~\cite{Kim:2024ppt} & $1.77\times10^{6}$ & $10^6$ \\
\hline\hline
\end{tabular}
\caption{
Background processes in the $Z\gamma\gamma$ analysis at the
HL-LHC with $\sqrt{s}=14\tev$.
The columns list the decay modes included in event generation
($\ell=e,\mu$), the $K$-factors and the corresponding
perturbative orders, the cross sections multiplied by the
$K$-factors, and the numbers of generated events.
}
\label{tab-backgrounds-zgaga}
\end{table}

We impose the following basic selection:
\begin{enumerate}[label=(\roman*)]
\item exactly two charged leptons (electrons or muons) of the
same flavor and opposite charge, each with $p_T>20\gev$, and
$|\eta|<2.5$ for electrons and $|\eta|<2.4$ for muons;
\item exactly two photon candidates with $p_T>20\gev$.
\end{enumerate}
Photon candidates include reconstructed photons and, for the
$Z\gamma j$ and $Z$+jets backgrounds, jets treated as photons with
the fake rate above.
The expected numbers of events after the basic selection are
listed in the first row of \autoref{tab-cutflow-zgaga} for BP1,
BP9, and the backgrounds.

\begin{figure}[tbp]
\centering
\includegraphics[width=\textwidth]{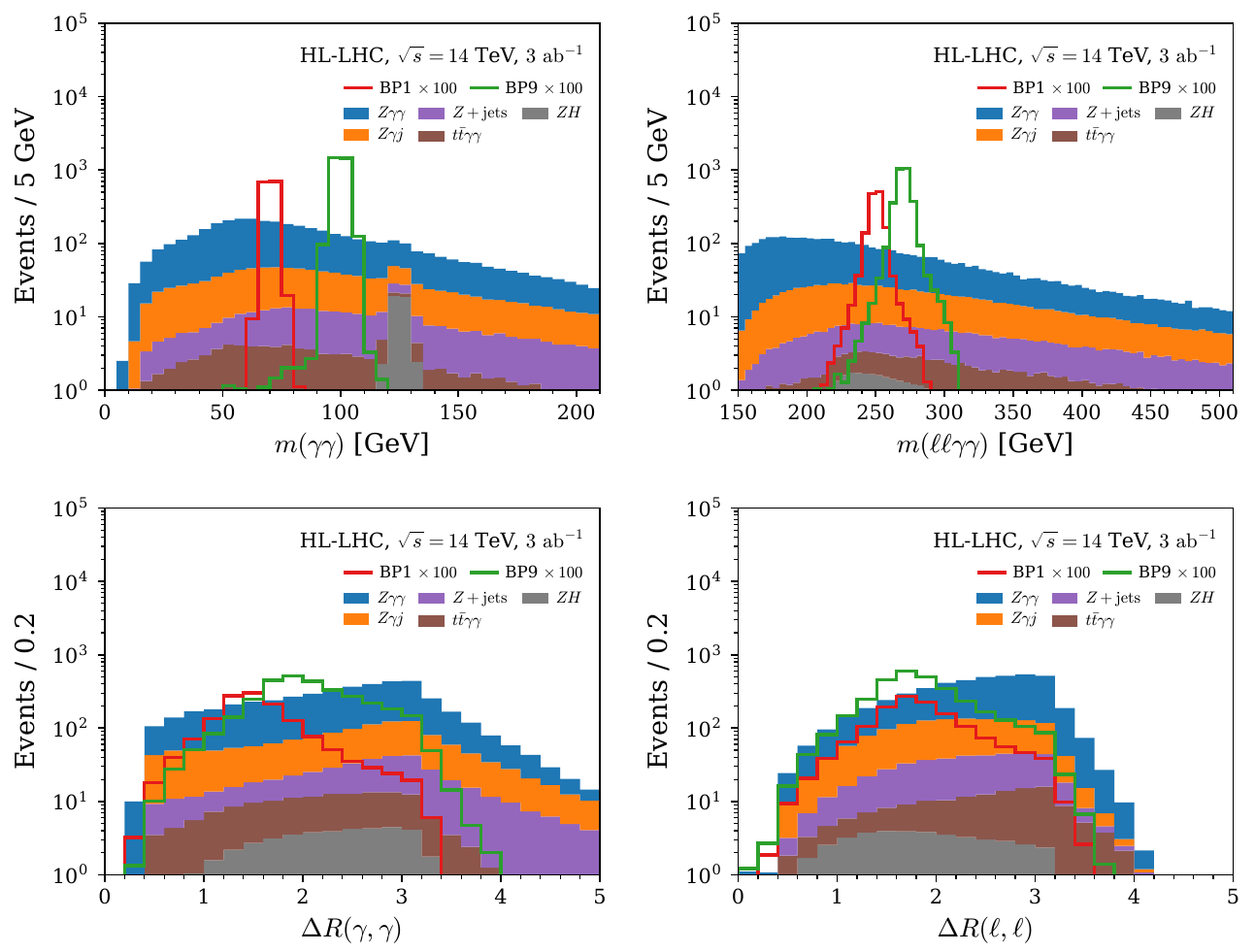}
\caption{
Distributions of $m(\gamma\gamma)$ (upper left),
$m(\ell\ell\gamma\gamma)$ (upper right),
$\Delta R(\gamma,\gamma)$ (lower left), and
$\Delta R(\ell,\ell)$ (lower right) after the basic selection at
$\sqrt{s}=14\tev$.
The signal is shown for BP1 ($m_h=70\gev$, $m_A=251\gev$; red
solid line)
and BP9 ($m_h=100\gev$, $m_A=270\gev$; green solid
line), scaled by a factor
of 100, and the backgrounds are stacked.
Event numbers correspond to the HL-LHC with $3\,\text{ab}^{-1}$.}
\label{fig:zgaga_kin}
\end{figure}

\autoref{fig:zgaga_kin} shows the distributions of the key
kinematic variables after the basic selection for BP1 and BP9.
Unlike $m(b\bar b)$, the signal $m(\gamma\gamma)$ distribution is
narrow and peaks at $m_h$: photon energies are measured in the
electromagnetic calorimeter with percent-level resolution, and,
unlike $b$-jets, photons lose no energy to neutrinos or
out-of-cone radiation.
The $m(\ell\ell\gamma\gamma)$ distribution likewise
peaks at $m_A$.
The backgrounds have broad mass distributions, except for the
diphoton resonance of the $ZH$ background at $125\gev$.
The $\Delta R(\gamma,\gamma)$ distribution peaks around 1.5 for
BP1 and 1.9 for BP9, reflecting the smaller boost of the heavier
$h$ in BP9, while the similar $\Delta R(\ell,\ell)$ distributions
indicate comparable $Z$ boosts.
The backgrounds favor larger separations, $\Delta R\simeq 3$, so
the angular variables provide useful discrimination in addition
to the invariant masses.

Based on these distributions, we apply the following cuts in
sequence:
\begin{enumerate}[label=(\roman*)]
\item the mass windows $|m(\ell\ell)-m_Z|<0.1\,m_Z$,
$|m(\gamma\gamma)-m_h|<0.1\,m_h$, and
$|m(\ell\ell\gamma\gamma)-m_A|<0.1\,m_A$;
\item $\Delta R(\ell,\ell)<2.6$, together with
$\Delta R(\gamma,\gamma)<2.0$ for $m_h=70\gev$ and
$\Delta R(\gamma,\gamma)<2.2$ for $m_h=100\gev$.
\end{enumerate}
Because the photon-based mass peaks are narrow and unshifted,
the mass windows are symmetric.
As in the $Zb\bar b$ analysis, the same cuts are applied to all
six benchmark points for a given $m_h$, with the
$m(\ell\ell\gamma\gamma)$ window centered on each $m_A$, and the
significance is evaluated with \autoref{eq-significance-sys} for
a 5\% background systematic uncertainty.

\begin{table}[t]
\centering
\setlength{\tabcolsep}{3pt}
\renewcommand{\arraystretch}{1.15}
\resizebox{\textwidth}{!}{%
\begin{tabular}{l|c|ccccc|c|c}
\hline\hline
\multicolumn{9}{c}{HL-LHC, $\sqrt{s}=14\tev$, $3\,\text{ab}^{-1}$, background uncertainty 5\%} \\
\hline
selection & $N_S$
& $Z\gamma\gamma$ & $ZH$ & $t\bar t\gamma\gamma$
& $Z\gamma j$ & $Z$+jets & total $N_B$ & $\mathcal{S}^{5\%}$ \\
\hline\hline
\multicolumn{9}{l}{BP1 ($m_h=70\gev$, $m_A=251\gev$)} \\
\hline
basic selection
& 14.29 & ~3240.64~ & 42.95 & 109.68
& 941.28 & 299.36 & 4633.92 & 0.06 \\
$|m(\ell\ell)-m_Z|<0.1\,m_Z$
& 13.15 & 2980.71 & 39.64 & 11.00
& 868.48 & 277.75 & 4177.58 & 0.06 \\
$|m(\gamma\gamma)-m_h|<0.1\,m_h$
& 13.05 & 395.75 & 0.024 & 1.16
& 88.95 & 22.73 & 508.61 & 0.38 \\
$|m(\ell\ell\gamma\gamma)-m_A|<0.1\,m_A$
& 12.92 & 65.99 & 0.0053 & 0.24
& 18.64 & 5.06 & 89.93 & 1.20 \\
$\Delta R(\gamma,\gamma)<2.0$, $\Delta R(\ell,\ell)<2.6$
& 9.86 & 31.74 & 0.0031 & 0.14
& 9.24 & 1.98 & 43.10 & 1.37 \\
\hline\hline
\multicolumn{9}{l}{BP9 ($m_h=100\gev$, $m_A=270\gev$)} \\
\hline
basic selection
& 31.84 & 3240.64 & 42.95 & 109.68
& 941.28 & 299.36 & 4633.92 & 0.13 \\
$|m(\ell\ell)-m_Z|<0.1\,m_Z$
& 29.37 & 2980.71 & 39.64 & 11.00
& 868.48 & 277.75 & 4177.58 & 0.13 \\
$|m(\gamma\gamma)-m_h|<0.1\,m_h$
& 29.21 & 338.65 & 0.045 & 1.21
& 100.20 & 31.63 & 471.73 & 0.90 \\
$|m(\ell\ell\gamma\gamma)-m_A|<0.1\,m_A$
& 28.99 & 87.11 & 0.012 & 0.34
& 27.64 & 8.39 & 123.48 & 2.18 \\
$\Delta R(\gamma,\gamma)<2.2$, $\Delta R(\ell,\ell)<2.6$
& 16.35 & 25.31 & 0.0071 & 0.17
& 7.63 & 1.85 & 34.96 & 2.46 \\
\hline\hline
\end{tabular}}
\caption{
Cut flow for BP1 ($m_h=70\gev$) and BP9 ($m_h=100\gev$) in the
$Z\gamma\gamma$ analysis at the HL-LHC with $\sqrt{s}=14\tev$ and
$3\,\text{ab}^{-1}$.
Each row shows, after the cuts are applied cumulatively from the
basic selection down to that row, the expected numbers of signal
events ($N_S$), background events for each process, and the number of total
background events ($N_B$), together with the significance
$\mathcal{S}^{5\%}$ for a 5\% background systematic uncertainty.
}
\label{tab-cutflow-zgaga}
\end{table}

\autoref{tab-cutflow-zgaga} presents the cut flow for BP1 and
BP9.
The $m(\ell\ell)$ window reduces the $t\bar t\gamma\gamma$
background by a factor of about ten while retaining 92\% of the
signal.
The $Z\gamma\gamma$ process remains the dominant background
throughout the selection.
The $m(\gamma\gamma)$ and $m(\ell\ell\gamma\gamma)$ windows
provide the strongest rejection: together with the $m(\ell\ell)$
window, they reduce the total background by a factor of about 52
(38) for BP1 (BP9) relative to the basic selection, while
retaining 90\% (91\%) of the signal.
The angular cuts further improve the signal-to-background ratio
by a factor of about 1.6 (2.0).
After all cuts, the significance reaches $\mathcal{S}=1.37$ for
BP1 and $2.46$ for BP9.

We also perform a BDT analysis with the same training and
evaluation settings as in the $Zb\bar b$ analysis, using 32
input variables:
\begin{equation}
\label{eq-bdt-inputs-zgaga}
\begin{aligned}
& p_T(\gamma_i),\ \eta(\gamma_i),\ \phi(\gamma_i),\
  p_T(\ell_i),\ \eta(\ell_i),\ \phi(\ell_i) \quad (i=1,2),\\
& m(\gamma\gamma),\ p_T(\gamma\gamma),\ m(\ell\ell),\ p_T(\ell\ell),\
  m(\ell\ell\gamma\gamma),\ p_T(\ell\ell\gamma\gamma),\\
& \Delta R(\gamma,\gamma),\ \Delta R(\ell,\ell),\
  \Delta R(\gamma\gamma,\ell\ell),\ \Delta\phi(\gamma,\gamma),\ \Delta\phi(\ell,\ell),\
  \Delta\phi(\gamma\gamma,\ell\ell),\\
& \frac{p_T(\gamma_2)}{p_T(\gamma_1)},\ \frac{p_T(\ell_2)}{p_T(\ell_1)},\
  p_T^Z+p_T^h,\ \frac{|p_T^Z-p_T^h|}{p_T^Z+p_T^h},\
  N_{\mathrm{jets}},\ H_T^{\mathrm{jets}},\ p_T(j_1),\ \slashed{E}_T,
\end{aligned}
\end{equation}
where $p_T^Z\equiv p_T(\ell\ell)$, $p_T^h\equiv p_T(\gamma\gamma)$,
and $H_T^{\mathrm{jets}}=\sum_j p_T(j)$.
The jet observables, $N_{\mathrm{jets}}$, $H_T^{\mathrm{jets}}$,
and $p_T(j_1)$, are computed from all jets except those treated as
photon candidates in the $Z\gamma j$ and $Z$+jets backgrounds.

\begin{figure}[t]
\centering
\includegraphics[width=\textwidth]{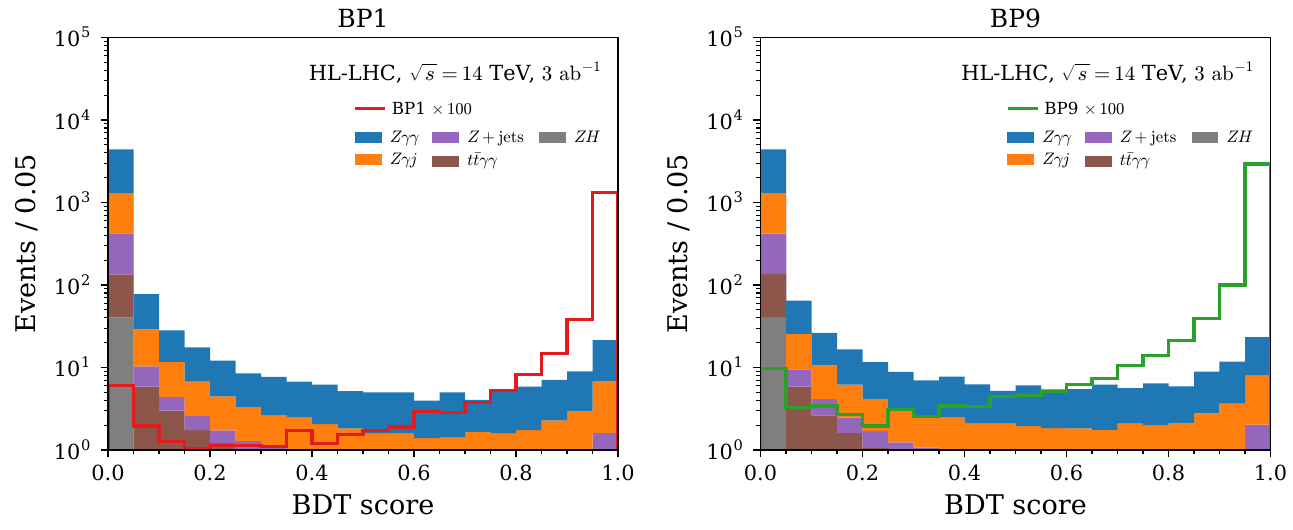}
\caption{
BDT score distributions for BP1 (left) and BP9 (right) for the
events passing the basic selection in the $Z\gamma\gamma$
analysis.
The signal (solid line) is scaled up by a factor of 100, and the
backgrounds are stacked.
The distributions show the expected numbers of events for the HL-LHC with
$\sqrt{s}=14~\text{TeV}$ and an
integrated luminosity of $3\,\text{ab}^{-1}$.
}
\label{fig-bdt-zgaga}
\end{figure}

As shown in \autoref{fig-bdt-zgaga}, the signal populates the BDT scores
near one, whereas most background events have low scores.
The $Z\gamma\gamma$ background, which shares the resonant
$Z\to\ell\ell$ decay and two isolated photons, rises again in
the highest bin.

\begin{table}[t]
\centering
\setlength{\tabcolsep}{6pt}
\renewcommand{\arraystretch}{1.3}
\begin{tabular}{l|cc|ccc|ccc}
\hline\hline
\multicolumn{9}{c}{$Z\gamma\gamma$ mode: $gg\to A\to Zh\to\ell^+\ell^-\gamma\gamma$} \\
\multicolumn{9}{c}{HL-LHC, $\sqrt{s}=14\tev$, $3\,\text{ab}^{-1}$, background uncertainty 5\%} \\
\hline
 &  &  & \multicolumn{3}{c|}{cut-based} & \multicolumn{3}{c}{BDT} \\
 & $m_h$ & $m_A$ & $N_S$ & $N_B$ & $\mathcal{S}^{5\%}$ & $N_S$ & $N_B$ & $\mathcal{S}^{5\%}$ \\
\hline
BP1  & 70 & 251 & 9.86  & 43.10 & 1.37 & 8.85  & 3.39 & 3.68 \\
BP2  & 70 & 260 & 8.96  & 41.02 & 1.28 & 7.36  & 2.78 & 3.38 \\
BP3  & 70 & 271 & 10.14 & 38.45 & 1.49 & 7.98  & 2.59 & 3.69 \\
BP4  & 70 & 281 & 9.26  & 36.38 & 1.41 & 7.31  & 2.82 & 3.34 \\
BP5  & 70 & 291 & 9.63  & 33.61 & 1.52 & 8.00  & 2.35 & 3.81 \\
BP6  & 70 & 300 & 18.11 & 31.96 & 2.83 & 15.06 & 2.13 & 6.41 \\
\hline
BP7  & 100 & 251 & 4.75  & 27.42 & 0.85  & 6.28  & 2.27 & 3.17 \\
BP8  & 100 & 260 & 8.92  & 31.01 & 1.47  & 9.86  & 1.79 & 4.86 \\
BP9  & 100 & 270 & 16.35 & 34.96 & 2.46  & 17.74 & 2.82 & 6.74 \\
BP10 & 100 & 279 & 27.64 & 36.06 & 3.94  & 30.19 & 3.98 & 9.18 \\
BP11 & 100 & 290 & 38.12 & 36.37 & 5.23  & 38.79 & 3.46 & 11.41 \\
BP12 & 100 & 301 & 84.45 & 35.36 & 10.40 & 89.70 & 4.47 & 19.39 \\
\hline\hline
\end{tabular}
\caption{
Expected numbers of signal and background events in the
$Z\gamma\gamma$ mode ($\ell^+\ell^-\gamma\gamma$ final state) at
the HL-LHC with $3\,\text{ab}^{-1}$ after the cut-based selection
and at the BDT working point, with the corresponding
significances for a 5\% background systematic uncertainty, for
the twelve benchmark points.
The masses $m_h$ and $m_A$ are given in GeV.
}
\label{tab-results-zgaga}
\end{table}

\autoref{tab-results-zgaga} compares the cut-based and BDT
results for all twelve benchmark points.
The BDT improves the significance for every benchmark point; for
BP1 and BP9, it increases from 1.37 and 2.46 to 3.68 and 6.74,
respectively, mainly through stronger background rejection.
With the BDT, all benchmark points exceed $3\sigma$, and BP6 and
BP9--BP12 exceed $5\sigma$.
Unlike in the $Zb\bar b$ mode, only a few background events
remain at the BDT working points, so the significance is limited
by statistics rather than by the background systematic
uncertainty.

The $Zb\bar b$ and $Z\gamma\gamma$ modes show opposite trends in
the significance (compare \autoref{tab-results-zbb} and
\autoref{tab-results-zgaga}): BP6 and BP12, which have the lowest
significances in the $Zb\bar b$ mode, have the highest in the
$Z\gamma\gamma$ mode for each $m_h$.
This is because BP6 and BP12 lie closest to the fermiophobic
limit, with $\xi^h_f\simeq 0.087$ and $0.070$, respectively, where
$\mathrm{BR}(h\to\gamma\gamma)$ is enhanced
(Sec.~\ref{sec-characteristics-SFOEWPT}).
The $Z\gamma\gamma$ mode thus complements the $Zb\bar b$ mode,
but only near the fermiophobic limit; SFOEWPT parameter points
with large $\tan\beta$ away from this limit remain difficult to
probe at the HL-LHC in either channel.

\section{Discovery Prospects for $e^+e^-\to Ah$ at the ILC}
\label{sec-analysis-ILC}

As shown in Sec.~\ref{sec-analysis-LHC}, the HL-LHC cannot probe
the entire SFOEWPT parameter space, mainly because of the
$\cot^2\beta$ suppression of $\sigma(gg\to A)$.
In this section, we examine the ILC operating at
$\sqrt{s}=500\gev$ with an integrated luminosity of
$4\,\text{ab}^{-1}$~\cite{Barklow:2015tja,Bambade:2019fyw,LinearColliderVision:2025hlt},
where $A$ is produced through its gauge coupling, independently
of the Yukawa couplings.
We assume unpolarized beams; the beam polarization planned at the
ILC would further enhance the $Z$-mediated signal, so our
estimates are conservative in this respect.
At an $e^+e^-$ collider, $A$ is produced in association with $h$
through $s$-channel $Z$-boson exchange, $e^+e^-\to Z^*\to Ah$,
with the $ZAh$ coupling proportional to $\cos(\beta-\alpha)$.
The cross section is therefore
$\sigma(e^+e^-\to Ah)=\cos^2(\beta-\alpha)\,\hat\sigma(m_A,m_h)$,
where $\hat\sigma$ depends only on $\sqrt{s}$ and the final-state
masses, independently of $\tan\beta$.
In the IS, $\cos^2(\beta-\alpha)\gtrsim 0.93$ for all SFOEWPT
parameter points, so the $ZAh$ coupling is nearly maximal.
The process is kinematically open for $m_A+m_h<\sqrt{s}$, which
at $\sqrt{s}=500\gev$ holds for all SFOEWPT parameter points with
$m_h=70\gev$ and requires $m_A\lesssim 400\gev$ for
$m_h=100\gev$.

Since $A$ decays dominantly into $Zh$, each signal event contains
two $h$ bosons.
We consider the final state in which one $h$ decays into
$b\bar b$ and the other into $\tau^+\tau^-$:
\begin{equation}
\label{eq-channel-ilc}
e^+e^-\to Z^* \to Ah\to Zhh\to \ell^+\ell^- b\bar b\,\tau^+\tau^-,
\end{equation}
where $\ell=e,\mu$.
Although the $b\bar b b\bar b$ final state has a larger branching
ratio, the $b\bar b\tau^+\tau^-$ final state allows a much easier
reconstruction of the two $h$ bosons: the $b$-tagged and
$\tau$-tagged jet pairs are each assigned to one $h$, without the
combinatorial ambiguity of pairing four $b$-jets.

\begin{figure}[t]
\centering
\includegraphics[width=\textwidth]{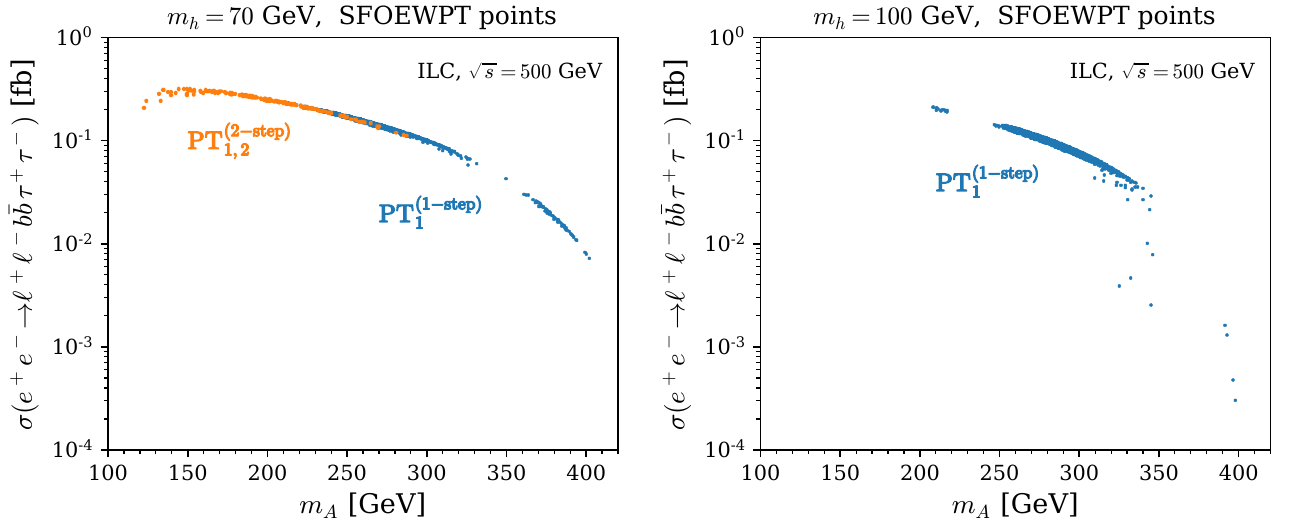}
\caption{
Signal cross section
$\sigma(e^+e^-\to A h \to \ell^+\ell^- b\bar b\,\tau^+\tau^-)$ at the ILC with $\sqrt{s}=500\gev$ for the
SFOEWPT parameter points, as a function of $m_A$, for
$m_h=70\gev$ (left) and $100\gev$ (right).
Blue and orange points denote one-step and two-step transitions,
respectively.
}
\label{fig-rate-ilc}
\end{figure}

\autoref{fig-rate-ilc} shows the signal cross section
\begin{equation}
\label{eq-sigma-ilc}
\begin{split}
\sigma(e^+e^-\to\ell^+\ell^- b\bar b\,\tau^+\tau^-) \equiv{}&
\sigma(e^+e^-\to Ah)\times\mathrm{BR}(A\to Zh)\times\mathrm{BR}(Z\to\ell\ell)\\
&\times 2\,\mathrm{BR}(h\to b\bar b)\,\mathrm{BR}(h\to\tau\tau)
\end{split}
\end{equation}
for the SFOEWPT parameter points, where the factor of 2 accounts
for the two ways of assigning the $b\bar b$ and $\tau^+\tau^-$
decays to the two identical $h$ bosons.
In contrast to $\sigma(gg\to A\to Zh)$ at the LHC
(\autoref{fig:xs_ggAZh}), the points form a narrow band, because
the signal rate is determined almost entirely by $m_A$ for a
given $m_h$.
For $m_h=70\gev$, the rate reaches about $0.3~\text{fb}$ at
$m_A\simeq 150\gev$ and decreases with $m_A$, falling steeply as
$m_A+m_h$ approaches $\sqrt{s}$.
For $m_h=100\gev$, it is about $0.2~\text{fb}$ for the small
group of points at $m_A\simeq 210\gev$, about $0.15~\text{fb}$ at
$m_A\simeq 250\gev$, and about $0.04~\text{fb}$ at
$m_A\simeq 335\gev$, falling below $10^{-3}~\text{fb}$ near
$m_A\simeq 400\gev$.
At the same $m_A$, the rate is smaller than for $m_h=70\gev$,
because the heavier $h$ raises the production threshold.
The only exceptions to the narrow band are a few points for
$m_h=100\gev$ at $m_A\simeq 310$--$350\gev$, which lie near the
fermiophobic limit; there, the reduced $\mathrm{BR}(h\to b\bar b)$
and $\mathrm{BR}(h\to\tau\tau)$ lower the signal rate.

Turning to the twelve benchmark points, we find that
$\sigma(e^+e^-\to Ah)$ ranges from $8.4$ to $19.1\,\text{fb}$,
decreasing with $m_A$ regardless of $\tan\beta$.
With $\mathrm{BR}(A\to Zh)=0.97$ to $1.00$,
$\mathrm{BR}(h\to b\bar b)=0.80$ to $0.84$, and
$\mathrm{BR}(h\to\tau\tau)=0.080$ to $0.083$, the signal cross
section in \autoref{eq-sigma-ilc} is $0.07$ to $0.17\,\text{fb}$,
corresponding to about 300 to 700 events with $4\,\text{ab}^{-1}$
before any selection.

For each benchmark point, we generate $10^5$ signal events with
\texttt{MadGraph5\_aMC@NLO} and \texttt{Pythia} as in
Sec.~\ref{subsec-bb}, at $\sqrt{s}=500\gev$ without
generator-level cuts.\footnote{We neglect initial-state radiation and beamstrahlung.
They lower the effective center-of-mass energy and smear the
recoil mass, but leave the invariant masses of the visible decay
products, which drive the BDT discrimination, unaffected.
Indeed, excluding the recoil mass from the BDT inputs changes the
final significances by at most about 1\%.}
The detector response is simulated with \texttt{Delphes} using
the \texttt{delphes\_card\_ILCgen.tcl} configuration, which models
the ILD detector~\cite{ILDConceptGroup:2020sfq}.
Jets are clustered with the Valencia
algorithm~\cite{Boronat:2014hva, Boronat:2016tgd} as implemented
in \texttt{FastJet}~\cite{Cacciari:2011ma}, with the
inter-particle and beam distances
\begin{equation}
\label{eq-vlc}
d_{ij}=\frac{2\min\left(E_i^{2\beta},E_j^{2\beta}\right)\left(1-\cos\theta_{ij}\right)}{R^2},
\qquad
d_{iB}=E_i^{2\beta}\sin^{2\gamma}\theta_{iB},
\end{equation}
where $E_i$ is the energy of particle $i$, $\theta_{ij}$ is the
angle between particles $i$ and $j$, and $\theta_{iB}$ is the
polar angle of particle $i$.
The clustering is run in the exclusive mode with exactly four
jets, using $R=2.0$, $\beta=1$, and $\gamma=0$ from the card.
With these values, $d_{ij}$ never exceeds $d_{iB}$, so that every
particle is clustered into one of the four jets.
For $b$-tagging, we use the loose working point of the card,
with an efficiency of about 80\% for $b$-jets and mistagging
rates of about 8\% for $c$-jets and 0.8\% for light-flavor jets~\cite{Asner:2013psa};
the exact values follow the energy-dependent parameterizations
of the card.
We identify $\tau$ leptons through their hadronic decays,
$\tau_\text{h}$, with the energy-dependent tagging efficiency
of the card, which reaches 65\% for $E>45\gev$.
The corresponding mistagging rates for $b$-, $c$-, and
light-flavor jets are at the level of a few percent.

The dominant background is the irreducible SM process
$e^+e^-\to\ell^+\ell^- b\bar b\,\tau^+\tau^-$.
Reducible backgrounds are expected to be minor.
The $t\bar tZ$ process with $Z\to\ell\ell$ and $t\to b\,\tau\nu$
has a cross section below about $1\,\text{ab}$ and yields
additional $\slashed{E}_T$.
Processes with fewer hard partons, such as
$e^+e^-\to ZZ\to\ell^+\ell^-b\bar b$ and $e^+e^-\to ZH$ with
$H\to b\bar b$, can also pass the selection, because the
exclusive clustering forces every event into four jets: the
$b$-quark jets and radiation are split into four jets, two of
which may be misidentified as $\tau_\text{h}$.
These contributions are suppressed by about three orders of
magnitude by the few-percent mistagging rates, and further by
the kinematic discrimination of the BDT.

The irreducible SM background
is generated with $p_T^\ell>10\gev$ and
$\Delta R(\ell,\ell)>0.4$ for all charged leptons, including the
$\tau$ leptons; no cut is needed for the $b$ quarks, whose mass
regulates the collinear region.
The resulting cross section is $9.9\,\text{ab}$, about one tenth
of the signal cross section.

We select events with the $\ell^+\ell^-b\bar b\,\tau^+\tau^-$
final state by imposing the following basic selection:
\begin{enumerate}[label=(\roman*)]
\item exactly two charged leptons (electrons or muons) of the
same flavor and opposite charge, each with $p_T>10\gev$;
\item exactly two $b$-tagged jets with $p_T>20\gev$;
\item exactly two $\tau_\text{h}$-tagged jets with
$p_T>15\gev$.
\end{enumerate}
All objects must lie within the tracker acceptance,
$|\cos\theta|<0.995$ ($|\eta|<3.0$).
The efficiency of the basic selection is limited mainly by the
two $\tau$ leptons: both decay hadronically in about 42\% of the
events, their visible transverse momenta pass the thresholds in
about 60\% of those, and $\tau$ tagging retains about 30\% of the
remainder.
The efficiency is 3.7\% to 4.3\% for the signal and 3.1\% for the
background, leaving about 1.2 background events with
$4\,\text{ab}^{-1}$.

As in the HL-LHC analysis, we train a BDT classifier with
\texttt{XGBoost} using the five-fold scheme of
Sec.~\ref{subsec-bb}.
The basic selection retains about 3.7 to $4.3\times10^{3}$ of the
$10^{5}$ simulated signal events for each benchmark point and
about $3\times10^{3}$ simulated background events.
We use 35 input variables:
\begin{equation}
\label{eq-bdt-input-ilc}
\begin{aligned}
&p_T(o_i),\ \eta(o_i),\\
&m(X),\ p_T(X),\ E(X),\ \Delta R(X),\ \Delta\phi(\slashed{E}_T,X),\\
&m(b\bar b\tau_\text{h}\tau_\text{h}),\ m(\ell\ell b\bar b),\ m(\ell\ell\tau_\text{h}\tau_\text{h}),\ \Delta R(b\bar b,\tau_\text{h}\tau_\text{h}),\\
&m_\text{vis},\ E_\text{vis},\ \slashed{E}_T,\ m_\text{recoil},
\end{aligned}
\end{equation}
where $o_i$ ($o=\ell,\,b,\,\tau_\text{h}$; $i=1,2$) denotes the two
selected objects of each type ordered in $p_T$, $X$ runs over the
pairs $\ell\ell$, $b\bar b$, and $\tau_\text{h}\tau_\text{h}$,
$\Delta R(X)$ is the separation between the two objects of the
pair $X$, $m_\text{vis}$ and $E_\text{vis}$ are the invariant mass
and energy of the six selected objects, and
$m_\text{recoil}=\sqrt{s+m^2(\ell\ell)-2\sqrt{s}\,E(\ell\ell)}$ is
the invariant mass recoiling against the $\ell\ell$ system.
The recoil mass exploits the known initial state at the ILC: for
the signal, the system recoiling against $Z\to\ell\ell$ consists
of the two $h$ bosons.
As in the HL-LHC analysis, the cut on the BDT score, which
defines the working point, is chosen to maximize $\mathcal{S}$ in
\autoref{eq-significance-sys}.
Owing to the clean environment of the
ILC~\cite{Asner:2013psa,Bambade:2019fyw}, we assume a background
systematic uncertainty of 1\%; since $N_B\lesssim 0.2$ at the
working points, the significance is insensitive to this choice.

\begin{figure}[t]
\centering
\includegraphics[width=\textwidth]{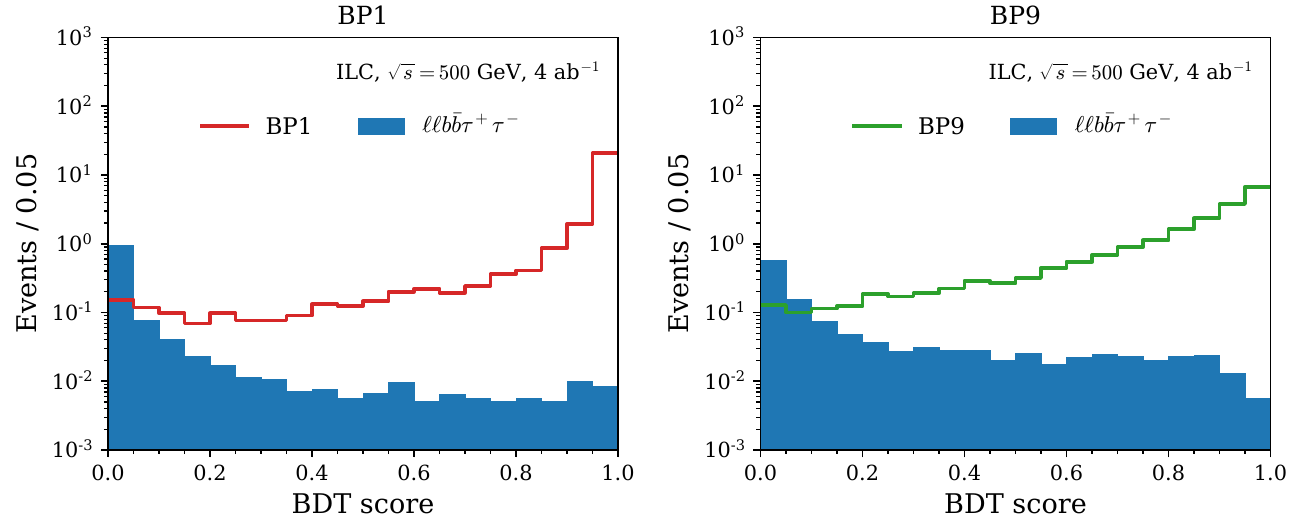}
\caption{
BDT score distributions for BP1 (left) and BP9 (right) for the
events passing the basic selection at the ILC.
The signal (solid line) and the
$\ell^+\ell^- b\bar b\,\tau^+\tau^-$ background (filled) are
shown without scaling.
Event numbers correspond to the ILC with $\sqrt{s}=500\gev$ and
$4\,\text{ab}^{-1}$.
}
\label{fig-bdt-ilc}
\end{figure}

\autoref{fig-bdt-ilc} shows the BDT score distributions for BP1 (left)
and BP9 (right).
The signal and background are well separated: the AUC is 0.99
for the benchmark points with $m_h=70\gev$ and 0.94 to 0.95 for
those with $m_h=100\gev$.
The separation is weaker for $m_h=100\gev$ because the signal
$m(b\bar b)$ distribution, shifted below $m_h$, overlaps with the
$Z\to b\bar b$ contribution to the background.

\begin{table}[t]
\centering
\setlength{\tabcolsep}{9pt}
\renewcommand{\arraystretch}{1.3}
\begin{tabular}{l|cc|ccc}
\hline\hline
\multicolumn{6}{c}{$e^+e^-\to Ah\to Zhh\to\ell^+\ell^-b\bar b\,\tau^+\tau^-$} \\
\multicolumn{6}{c}{ILC, $\sqrt{s}=500\gev$, $4\,\text{ab}^{-1}$, background uncertainty 1\%} \\
\hline
 & $m_h$ & $m_A$ & $N_S$ & $N_B$ & $\mathcal{S}^{1\%}$ \\
\hline
BP1 & 70 & 251 & 25.9 & 0.101 & 15.4 \\
BP2 & 70 & 260 & 23.4 & 0.103 & 14.5 \\
BP3 & 70 & 271 & 21.1 & 0.103 & 13.6 \\
BP4 & 70 & 281 & 18.9 & 0.101 & 12.7 \\
BP5 & 70 & 291 & 16.4 & 0.101 & 11.6 \\
BP6 & 70 & 300 & 14.5 & 0.105 & 10.7 \\
\hline
BP7 & 100 & 251 & 19.6 & 0.143 & 12.5 \\
BP8 & 100 & 260 & 17.2 & 0.136 & 11.6 \\
BP9 & 100 & 270 & 17.2 & 0.134 & 11.6 \\
BP10 & 100 & 279 & 15.0 & 0.161 & 10.4 \\
BP11 & 100 & 290 & 13.1 & 0.165 & 9.49 \\
BP12 & 100 & 301 & 10.4 & 0.161 & 8.22 \\
\hline\hline
\end{tabular}
\caption{
Expected numbers of signal and background events in the
$\ell^+\ell^-b\bar b\,\tau^+\tau^-$ final state at the ILC with
$4\,\text{ab}^{-1}$ at the BDT working point, with the
corresponding significances for a 1\% background systematic
uncertainty, for the twelve benchmark points.
The background is the irreducible
$\ell^+\ell^- b\bar b\,\tau^+\tau^-$ process.
The masses $m_h$ and $m_A$ are given in GeV.
}
\label{tab-results-ilc}
\end{table}

\autoref{tab-results-ilc} summarizes, for all twelve benchmark
points, the expected numbers of signal and background events at
the BDT working point, together with the corresponding
significances for a 1\% background systematic uncertainty.
The BDT retains 10 to 26 signal events, most of those passing
the basic selection, while reducing the background to 0.10 to
0.17 events.
The significance ranges from $\mathcal{S}^{1\%}=15.4$ for BP1 to
$8.2$ for BP12, well above $5\sigma$ for all twelve benchmark
points.
Since $N_B\ll 1$, the Asimov formula, which relies on the
asymptotic approximation, should be regarded only as an
estimate; the conclusion is nevertheless robust, because with
$N_B\lesssim 0.17$ the Poisson probability that the background
alone yields six or more events is below $10^{-7}$, whereas even
BP12 is expected to yield about 10 signal events.
In particular, BP6 and BP12, which have the lowest significances
in the HL-LHC $Zb\bar b$ mode, reach $\mathcal{S}^{1\%}=10.7$ and
$8.2$.
Since the signal rate at fixed $m_A$ is nearly independent of
$\tan\beta$ (\autoref{fig-rate-ilc}), these results extend to the
SFOEWPT parameter points with larger $\tan\beta$ that the HL-LHC
cannot reach.
The two-step transitions for $m_h=70\gev$ (orange points in
\autoref{fig-rate-ilc}) lie at lighter pseudoscalars,
$m_A\in[123,287]\gev$, with signal cross sections of $0.11$ to
$0.32\,\text{fb}$, comparable to or larger than those of the
benchmark points.
With the same irreducible background, the two-step region is
therefore expected to be within the reach of the ILC as well.

The ILC reach is limited only toward the kinematic limit and near
the fermiophobic limit.
As $m_A+m_h$ approaches $\sqrt{s}$, the signal cross section
falls below about $0.03\,\text{fb}$, which yields fewer than about
five signal events after the selection; these points would
require a higher $\sqrt{s}$.
The few points near the fermiophobic limit, where
$\mathrm{BR}(h\to b\bar b)$ and $\mathrm{BR}(h\to\tau\tau)$ are
suppressed, are instead those for which
$\mathrm{BR}(h\to\gamma\gamma)$ is enhanced, favoring the HL-LHC
$Z\gamma\gamma$ mode.

\section{Conclusions}
\label{sec-conclusions}

We have investigated the collider phenomenology of the parameter
regions supporting strong first-order electroweak phase
transitions (SFOEWPTs) in the inverted scenario (IS) of the
Type-I two-Higgs-doublet model, in which the heavier CP-even
Higgs boson $H$ is identified with the observed $125\gev$ scalar.
For two representative masses of the lighter CP-even Higgs boson,
$m_h=70$ and $100\gev$, we performed parameter scans
incorporating theoretical, experimental, and cosmological
constraints.
Out of $10^5$ physical parameter points for each $m_h$, we
identified 2471 and 3061 SFOEWPT parameter points, respectively.
For $m_h=100\gev$, all SFOEWPTs proceed through a one-step
transition.
For $m_h=70\gev$, 188 two-step SFOEWPT points appear in addition
to 2283 one-step points, extending the viable parameter space
toward lighter pseudoscalars.
The SFOEWPT condition confines the parameter points to a compact
region: the one-step points lie at $m_A\simeq 200$--$420\gev$
with a charged Higgs boson nearly degenerate with $A$; all
SFOEWPT points have a small soft $Z_2$-breaking parameter
$m_{12}^2$, so that the masses of $A$ and $H^\pm$ arise mainly
from the quartic couplings.
At fixed $m_A$, however, $\tan\beta$ still varies by a factor of
about 2 to 2.5, which has important consequences for collider
searches.

At the high-luminosity LHC (HL-LHC) with $\sqrt{s}=14\tev$ and
an integrated luminosity of $3\,\text{ab}^{-1}$, we surveyed the
production mechanisms of the additional Higgs bosons.
Gluon fusion production of the pseudoscalar $A$, followed by
$A\to Zh$, yields the largest signal rates.
Since $h\to b\bar b$ is the dominant decay mode of the light
CP-even Higgs boson over most of the SFOEWPT parameter space, we
focused on the $gg\to A\to Z(\to\ell^+\ell^-)h(\to b\bar b)$
channel with $\ell=e,\mu$.
The signal rate, however, varies considerably even at fixed
$m_A$, primarily because the gluon fusion cross section scales
as $\cot^2\beta$.
We therefore selected twelve optimistic benchmark points with
relatively large signal rates among the SFOEWPT parameter points.
For these benchmark points, a detector-level cut-based analysis
yields significances of $2.00$--$4.51\sigma$, assuming a 5\%
background systematic uncertainty, and none reaches the
$5\sigma$ discovery level.
Boosted decision trees (BDTs) improve the significances to
$3.36$--$8.49\sigma$, but only eight of the twelve benchmark
points exceed $5\sigma$.
Given the substantially smaller signal rates of many other
SFOEWPT parameter points, we conclude that the HL-LHC cannot
probe the entire SFOEWPT parameter space through this channel.

We also studied the complementary $Z\gamma\gamma$ mode, arising
from $h\to\gamma\gamma$.
Although the diphoton branching ratio is generally much smaller
than that of $h\to b\bar b$, the clean diphoton signature
provides effective discrimination against the SM backgrounds.
With a BDT analysis, the significances range from $3.17$ to
$19.39\sigma$, and five benchmark points exceed $5\sigma$.
The two modes show opposite trends: the benchmark points closest
to the fermiophobic limit of $h$, where the suppression of the
fermionic decays enhances $\mathrm{BR}(h\to\gamma\gamma)$, are
the weakest in the $Zb\bar b$ mode but the strongest in the
$Z\gamma\gamma$ mode.
Combining the two signatures therefore extends the HL-LHC reach,
although SFOEWPT parameter points with large $\tan\beta$ away
from the fermiophobic limit remain difficult to probe in either
mode.

Finally, we investigated the discovery prospects at the
International Linear Collider (ILC) with $\sqrt{s}=500\gev$ and
an integrated luminosity of $4\,\text{ab}^{-1}$, through
$e^+e^-\to Ah\to Zhh\to\ell^+\ell^-b\bar b\,\tau^+\tau^-$.
The $e^+e^-\to Ah$ cross section is governed by the $ZAh$ gauge
coupling, which is nearly maximal in the IS and independent of
$\tan\beta$.
Consequently, unlike at the HL-LHC, the signal rate at the ILC
lies in a narrow band at fixed $m_A$ and $m_h$, except near the
fermiophobic limit of $h$.
The twelve benchmark points, selected for their optimistic
HL-LHC signal rates, are therefore representative of the ILC
signal rates across the SFOEWPT parameter space.
Our detector-level BDT analysis yields significances of
$8.2$--$15.4\sigma$ for all twelve benchmark points, assuming a
1\% background systematic uncertainty.
Because the signal rate varies so little, this high sensitivity
is expected to extend to most SFOEWPT parameter points within
the kinematic reach of the ILC.
These results highlight the potential of the ILC to probe the
SFOEWPT parameter space far more uniformly than the HL-LHC.

Our study illustrates how cosmology and colliders complement each
other in probing extended Higgs sectors.
The SFOEWPT requirement sharply restricts the scalar spectrum,
turning a condition on the early Universe into concrete collider
targets.
Testing them requires both the HL-LHC, which can discover the
most favorable parameter points, and the ILC, which can probe
most of the remaining parameter space independently of
$\tan\beta$.

\acknowledgments

The work of KC and SL is supported by the National Science \& Technology Council under grant no. NSTC 113-2112-M-007-041-MY3.
The work of MK is supported by the National Science
and Technology Council under grant No. 114-2639-M-002-006-ASP. 
The work of JS was supported by the National Research
Foundation of Korea grant unded by the Korea government (MSIT), Grant No.~RS-2026-25588929.

\bibliographystyle{apsrev}
\bibliography{collider-SFOEWPT-2HDM-Type1}

\end{document}